\documentclass[aps,superscriptaddress,showkeys]{revtex4}
\usepackage{braket}
\usepackage{amsmath}
\usepackage{amssymb}
\usepackage{amsthm}
\usepackage{graphicx}
\usepackage[colorlinks,
            linkcolor=blue,
            anchorcolor=blue,
            citecolor=blue]{hyperref}
\usepackage{appendix}

\makeatletter 
\newcommand{\Rmnum}[1]{\expandafter\@slowromancap\romannumeral #1@}
\makeatother
\theoremstyle{definition}
\newtheorem{theorem}{Theorem}

\newtheorem{lemma}[theorem]{Lemma}
\newtheorem{proposition}[theorem]{Proposition}

\newtheorem{example}[theorem]{Example}
\newtheorem*{remark}{Remark}

\begin{document}

\title{A nonlinear lower bound of concurrence induced by conical 2-designs}

\author{Hao-Fan Wang}
\email[]{haofanwang@buaa.edu.cn}
\affiliation{LMIB(Beihang University), Ministry of Education, and School of Mathematical Sciences, Beihang University, Beijing 100191, China}
\author{Haobo Ma}
\email[]{auric@aelf.io}
\affiliation{ChronoAI Pte Ltd, Singapore}
\affiliation{The Omega Institute, Singapore}
\author{Wenlin Zhang}
\email[]{e1327962@u.nus.edu}
\affiliation{National University of Singapore, Singapore}
\affiliation{The Omega Institute, Singapore}
\author{Lin Chen}
\email[Corresponding author: ]{linchen@buaa.edu.cn}
\affiliation{LMIB(Beihang University), Ministry of Education, and School of Mathematical Sciences, Beihang University, Beijing 100191, China}

\begin{abstract}
We derive a nonlinear lower bound for concurrence based on conical 2-designs. We prove that, for any bipartite state, our lower bound is tighter than several existing lower bounds. Moreover, the bound is independent of the choice of conical 2-designs, and it can be experimentally accessed without full state reconstruction via quantum measurements constituting conical 2-designs.
\end{abstract}


\maketitle

\section{Introduction}
Conical 2-designs \cite{Graydon1,Graydon2}, introduced as a generalization of complex projective 2-designs \cite{q2design}, have various applications in quantum theory, including separability criteria \cite{ESIC,EGSIC,ESM,EGSM,EESM,SCgeneral}, uncertainty relations for quantum measurements \cite{Uncertainty1,Uncertainty2,SCgeneral}, average coherence based on skew information \cite{Acoherence}, and Schmidt number criteria \cite{Schmidt1,Schmidt2,Schmidt3}. Indeed, many well-known quantum measurements are conical 2-designs, such as complete sets of mutually unbiased bases (MUBs) \cite{MUB}, general symmetric informationally complete positive operator-valued measures (GSIC POVMs) \cite{GSIC}, informationally complete $(N,M)$-POVMs \cite{SM0}, and equidistant mutually unbiased generalized equiangular tight frames \cite{GETF}.\par

A pivotal issue in quantum theory is how to quantify and estimate entanglement in composite systems without requiring reconstruction of the entire density matrix \cite{Tomography}. One of the most well-known entanglement measures is concurrence \cite{Rungta,Mintert}, which has an analytic formula for two-qubit quantum states \cite{Wootters}. Unfortunately, in high-dimensional systems, analytical formulas for concurrence are known only for a few specific quantum states \cite{isoconcurrence,Wernerconcurrence}. To estimate the concurrence of general bipartite states, numerous lower bounds of concurrence have been developed. The earliest such work is Ref.\cite{LowBound0}, which provided a lower bound of concurrence based on the positive partial transpose (PPT) criterion \cite{PPT1,PPT2} and the realignment criterion \cite{CCNR1,CCNR2}. Subsequently, Ref.\cite{LBEW} proposed the lower bounds of concurrence based on entanglement witnesses. Later, lower bounds of concurrence obtained from local orthogonal observables (LOOs) were introduced in Ref.\cite{LBLUR}, and were further enhanced in Ref.\cite{LBLOO}. Since then various lower bounds have been presented using various methods \cite{LB1,LB2,LB3,LB4,LB5,LB6,LB7,LB8}. Recently, Ref.\cite{LBSM} derived a lower bound of concurrence from informationally complete $(N,M)$-POVMs via the conical 2-design property. This bound can be experimentally accessed without full state reconstruction, and it has been generalized in Refs.\cite{LBGSM,LBGEM,HFWang}.\par

In this work, we provide a nonlinear lower bound of concurrence based on conical 2-designs. We prove that, for any bipartite state, this lower bound is tighter than several existing lower bounds, including the lower bounds based on local orthogonal observables \cite{LBLUR,LBLOO}, the linear lower bounds induced by conical 2-designs \cite{LBSM,LBGSM,LBGEM}, and the lower bound from  realignment \cite{LowBound0}. In fact, this bound is independent of the choice of conical 2-designs, and it can be experimentally accessed without full state reconstruction via quantum measurements constituting conical 2-designs. Some detailed examples are also given to illustrate the advantages of this lower bound. \par

The remainder of this paper is structured as follows: In Sec.~\ref{sec:Pre}, we clarify the fundamental concepts and main knowledge used in this work. In Sec.~\ref{sec:nlBound}, we derive a nonlinear lower bound of concurrence induced by conical 2-designs, and compare it with several existing lower bounds. Finally, in Sec.~\ref{Sec:concl+discu}, we summarize our results and provide discussions.\par

\section{Preliminaries}\label{sec:Pre}
In this section, we introduce the main facts and tools used in this paper. First, we recall the definition of concurrence. Let $\mathcal{H}_{A}$ and $\mathcal{H}_{B}$ be Hilbert spaces of dimensions $d_{A}$ and $d_{B}$, respectively. The concurrence of a pure state $\ket{\psi}\in\mathcal{H}_{A}\otimes\mathcal{H}_{B}$ is defined by \cite{Rungta}
\begin{equation}
    C(\ket{\psi})=\sqrt{2[1-{\rm tr}(\rho_{A}^{2})]}, 
\end{equation}
where $\rho_{A}={\rm tr}_{B}(\ket{\psi}\bra{\psi})$ is the reduced state obtained by the partial trace computed over subsystem $B$. The concurrence is extended to mixed states $\rho$ by the convex roof extension \cite{Mintert}, 
\begin{equation}
    C(\rho)=\min\limits_{\{p_{i},\ket{\psi_{i}}\}}\sum_{i}p_{i}C(\ket{\psi_{i}}),
\end{equation}
where the minimum is taken over all possible pure state decompositions of $\rho=\sum\limits_{i}p_{i}\ket{\psi_{i}}\bra{\psi_{i}}$, with $p_{i}\geq 0$ and $\sum\limits_{i}p_{i}=1$. Indeed, a bipartite state $\rho$ is separable if and only if $C(\rho)=0$.\par

The enhanced lower bound of concurrence based on local orthogonal observables is given by Eq.(24) in Ref.\cite{LBLOO}. This bound can be stated as follows. Let $\{G_{\mu}^{A}\}_{\mu=1}^{d_{A}^{2}}$ be an orthonormal basis of Hermitian operators on the $d_{A}$-dimensional Hilbert space $\mathcal{H}_{A}$ and $\{G_{\nu}^{B}\}_{\nu=1}^{d_{B}^{2}}$ be an orthonormal basis of Hermitian operators on the $d_{B}$-dimensional Hilbert space $\mathcal{H}_{B}$. For a bipartite state $\rho$ on $\mathcal{H}_{A}\otimes\mathcal{H}_{B}$, we define $\rho_{A}=\operatorname{tr}_{B}(\rho)$, $\rho_{B}=\operatorname{tr}_{A}(\rho)$, 
\begin{equation*}
   \tau_{\mu\nu}=\operatorname{tr}(\rho(G_{\mu}^{A}\otimes G_{\nu}^{B}))-{\rm tr}(\rho_{A}G_{\mu}^{A}){\rm tr}(\rho_{B}G_{\nu}^{B}),
\end{equation*}
and $\tau(\rho)=(\tau_{\mu\nu})_{d_{A}^{2}\times d_{B}^{2}}$. Then concurrence $C(\rho)$ satisfies 
\begin{equation}\label{Eq:enlowbound_LOO}
  C(\rho)\geq B_{\rm eLOO}(\rho):=\sqrt{\frac{2}{d(d-1)}}\left(\|\tau(\rho)\|_{\rm tr}+\frac{\operatorname{tr}(\rho_{A}^{2})+\operatorname{tr}(\rho_{B}^{2})}{2}-1\right),
\end{equation}
where $d=\min\{d_{A},d_{B}\}$ and $\|X\|_{\rm tr}={\rm tr}\sqrt{X^{\dagger}X}$ is the trace norm. In fact, this bound is independent of the choice of orthonormal Hermitian operator basis.\par

The lower bound of concurrence obtained from realignment \cite{LowBound0} can be stated as follows. For any bipartite state $\rho$ on $\mathcal{H}_{A}\otimes\mathcal{H}_{B}$, one has 
\begin{equation}\label{conRE}
C(\rho)\geq B_{\rm realign}(\rho):=\sqrt{\dfrac{2}{d(d-1)}}(\|\mathcal{R}(\rho)\|_{\rm tr}-1),
\end{equation}
where $d=\min\{d_{A},d_{B}\}$ and $\mathcal{R}(\rho)=\sum\limits_{i,j=1}^{d_{A}}\sum\limits_{k,l=1}^{d_{B}}\braket{ik|\rho|jl}\ket{ij}\bra{kl}$ is the realigned matrix of $\rho$. It is well known that the inequality $B_{\rm eLOO}(\rho)\geq B_{\rm realign}(\rho)$ holds for every bipartite state $\rho$ on $\mathcal{H}_{A}\otimes\mathcal{H}_{B}$.\par

Next, we recall the definition and some properties of conical 2-designs \cite{Graydon1,Graydon2}. A conical 2-design is a finite set $E=\{E_{k}\}_{k=1}^{m}$ of positive semidefinite operators on the $d$-dimensional Hilbert space $\mathcal{H}$ satisfying
\begin{equation}\label{Eq:conical}
    \sum\limits_{k=1}^{m}E_{k}\otimes E_{k}=\alpha_{E}I+\beta_{E}F, 
\end{equation}
for some constants $\alpha_{E}\geq\beta_{E}>0$, where $I$ and $F$ are the identity operator and the swap operator on $\mathcal{H}\otimes\mathcal{H}$.\par

Following the proof method in Refs.\cite{LBSM,LBGSM,LBGEM,HFWang}, we can derive the following lower bound of concurrence based on conical 2-designs.\par

\begin{proposition}\label{pp:lowbound_conical}
    Let $E_{A}=\{E_{k}^{A}\}_{k=1}^{m_{A}}$ be a conical 2-design on the $d_{A}$-dimensional Hilbert space $\mathcal{H}_{A}$ and $E_{B}=\{E_{k}^{B}\}_{k=1}^{m_{B}}$ be a conical 2-design on the $d_{B}$-dimensional Hilbert space $\mathcal{H}_{B}$. For any bipartite state $\rho$ on $\mathcal{H}_{A}\otimes\mathcal{H}_{B}$, we define the correlation operator as follows
    \begin{equation}
        \mathcal{P}(\rho)=\sum\limits_{k=1}^{m_{A}}\sum\limits_{l=1}^{m_{B}}\operatorname{tr}\bigl[\rho(E_{k}^{A}\otimes E_{l}^{B})\bigr]\ket{h_k}\bra{w_{l}},
    \end{equation}
    where $\{\ket{h_{k}}|k=1,2,\cdots,m_{A}\}$ and $\{\ket{w_{l}}|l=1,2,\cdots,m_{B}\}$ are orthonormal basis for $\mathbb{C}^{m_{A}}$ and $\mathbb{C}^{m_{B}}$, respectively. Then concurrence $C(\rho)$ satisfies
    \begin{equation}\label{Eq:lowbound_conical}
        C(\rho)\geq B_{_{E_{A},E_{B}}}(\rho):=(\sqrt{\beta_{E_{A}}}\sqrt{\beta_{E_{B}}})^{-1}\sqrt{\frac{2}{d(d-1)}}\left(\|\mathcal{P}(\rho)\|_{\rm tr}-\sqrt{\beta_{E_{A}}+\alpha_{E_{A}}}\sqrt{\beta_{E_{B}}+\alpha_{E_{B}}}\right),
    \end{equation}
    where $d=\min\{d_{A},d_{B}\}$.
\end{proposition}
\begin{proof}
    See the proof in Appendix \ref{Appendix pp:lowbound_conical}. 
\end{proof}

Indeed, Proposition \ref{pp:lowbound_conical} recovers the lower bounds presented in Refs.\cite{LBSM,LBGSM,LBGEM} by taking specific conical 2-designs.
Since a bipartite state is separable if and only if its concurrence is zero, Proposition \ref{pp:lowbound_conical} also recovers the separability criteria given in Refs.\cite{ESIC,EGSIC,ESM,EGSM}.

\section{A nonlinear lower bound from conical 2-designs}\label{sec:nlBound}
In this section, we provide a nonlinear lower bound of concurrence based on conical 2-designs, and compare it with other existing lower bounds. We begin this section by introducing this lower bound.\par

\begin{theorem}\label{pp:nonlinearlowbound_conical}
    Let $E_{A}=\{E_{k}^{A}\}_{k=1}^{m_{A}}$ be a conical 2-design on the $d_{A}$-dimensional Hilbert space $\mathcal{H}_{A}$ and $E_{B}=\{E_{k}^{B}\}_{k=1}^{m_{B}}$ be a conical 2-design on the $d_{B}$-dimensional Hilbert space $\mathcal{H}_{B}$. For any bipartite state $\rho$ on $\mathcal{H}_{A}\otimes\mathcal{H}_{B}$, we define $\rho_{A}=\operatorname{tr}_{B}(\rho)$, $\rho_{B}=\operatorname{tr}_{A}(\rho)$, and 
    \begin{equation}
        \mathcal{Q}(\rho)=\sum\limits_{k=1}^{m_{A}}\sum\limits_{l=1}^{m_{B}}\operatorname{tr}\bigl[(\rho-\rho_{A}\otimes\rho_{B})(E_{k}^{A}\otimes E_{l}^{B})\bigr]\ket{h_k}\bra{w_{l}},
    \end{equation}
    where $\{\ket{h_{k}}|k=1,2,\cdots,m_{A}\}$ and $\{\ket{w_{l}}|l=1,2,\cdots,m_{B}\}$ are orthonormal basis for $\mathbb{C}^{m_{A}}$ and $\mathbb{C}^{m_{B}}$, respectively. Then concurrence $C(\rho)$ satisfies
    \begin{equation}\label{Eq:enlowbound_conical}
        C(\rho)\geq (\sqrt{\beta_{E_{A}}}\sqrt{\beta_{E_{B}}})^{-1}\sqrt{\frac{2}{d(d-1)}}\left(\|\mathcal{Q}(\rho)\|_{\rm tr}-\sqrt{\beta_{E_{A}}[1-\operatorname{tr}(\rho_{A}^{2})]\beta_{E_{B}}[1-\operatorname{tr}(\rho_{B}^{2})]}\right),
    \end{equation}
    where $d=\min\{d_{A},d_{B}\}$, and $\|X\|_{\rm tr}={\rm tr}\sqrt{X^{\dagger}X}$ is the trace norm.
\end{theorem}
\begin{proof}
    See the proof of this theorem in Appendix \ref{Appendix:thm}. \par
\end{proof}

\begin{remark}
    In fact, Theorem \ref{pp:nonlinearlowbound_conical} recovers the separability criteria given in Refs.\cite{SCSM,SCXu} by taking specific conical 2-designs.
\end{remark}

Next, we show that the lower bound from our Theorem \ref{pp:nonlinearlowbound_conical} is always tighter than the lower bound $B_{\rm eLOO}(\rho)$ proposed in Ref.\cite{LBLOO}.\par

\begin{proposition}\label{pp:geqeLOO}
    Let $\rho$ be a bipartite state on $\mathcal{H}_{A}\otimes\mathcal{H}_{B}$. If $B(\rho)$ denotes the lower bound of concurrence given by Eq.\eqref{Eq:enlowbound_conical} in Theorem \ref{pp:nonlinearlowbound_conical} and $B_{\rm eLOO}(\rho)$ denotes the lower bound of concurrence given by Eq.\eqref{Eq:enlowbound_LOO}, then $B(\rho)\geq B_{\rm eLOO}(\rho)$.
\end{proposition}
\begin{proof}
    Let $\{G_{\mu}^{A}\}_{\mu=1}^{d_{A}^{2}}$ be an orthonormal basis of Hermitian operators on $\mathcal{H}_{A}$ with $G_{1}=\frac{1}{\sqrt{d_{A}}}\mathbb{I}_{d_{A}}$. Let $\{G_{\nu}^{B}\}_{\nu=1}^{d_{B}^{2}}$ be an orthonormal basis of Hermitian operators on $\mathcal{H}_{B}$ with $G_{1}=\frac{1}{\sqrt{d_{B}}}\mathbb{I}_{d_{B}}$. Define 
   \begin{equation*}
   \begin{split}
       w_{k\mu}^{A}=\operatorname{tr}(E_{k}^{A}G_{\mu}^{A}),\enspace & W_{A}=(w_{k\mu}^{A})_{m_{A}\times d_{A}^{2}},\\
       w_{l\nu}^{B}=\operatorname{tr}(E_{l}^{B}G_{\nu}^{B}),\enspace & W_{B}=(w_{l\nu}^{B})_{m_{B}\times d_{B}^{2}}.
   \end{split}
   \end{equation*}
    Since $E_{k}^{A}=\sum\limits_{\mu=1}^{d_{A}^{2}}\operatorname{tr}(E_{k}^{A}G_{\mu}^{A})G_{\mu}^{A}$ and $E_{l}^{B}=\sum\limits_{\nu=1}^{d_{B}^{2}}\operatorname{tr}(E_{l}^{B}G_{\nu}^{B})G_{\nu}^{B}$, we have
   \begin{equation*}
   \begin{split}
       \operatorname{tr}\bigl[(\rho-\rho_{A}\otimes\rho_{B})(E_{k}^{A}\otimes E_{l}^{B})\bigr] 
      & =\sum_{\mu=1}^{d_{A}^{2}}\sum_{\nu=1}^{d_{B}^{2}}\operatorname{tr}(E_{k}^{A}G_{\mu}^{A})\operatorname{tr}(E_{l}^{B}G_{\nu}^{B})\operatorname{tr}\bigl[(\rho-\rho_{A}\otimes\rho_{B})(G_{\mu}^{A}\otimes G_{\nu}^{B})\bigr] \\
      & =(W_{A}\tau(\rho)W_{B}^{\mathsf{T}})_{kl}.
   \end{split}
   \end{equation*}
   Hence $\|\mathcal{Q}(\rho)\|_{\rm tr}=\|W_{A}\tau(\rho)W_{B}^{\mathsf{T}}\|_{\rm tr}$. From $\sum\limits_{k=1}^{m_{A}}E_{k}^{A}\otimes E_{k}^{A}=\alpha_{E_{A}}I+\beta_{E_{A}}F$, we obtain 
\begin{equation*}
\begin{split}
    (W_{A}^{\mathsf{T}}W_{A})_{\mu\nu} & =\sum\limits_{k=1}^{m_{A}}\operatorname{tr}(E_{k}^{A}G_{\mu}^{A})\operatorname{tr}(E_{k}^{A}G_{\nu}^{A})
    =\sum\limits_{k=1}^{m_{A}}\operatorname{tr}\bigl[(E_{k}^{A}\otimes E_{k}^{A})(G_{\mu}^{A}\otimes G_{\nu}^{A})\bigr]\\
    & =\beta_{E_{A}}\operatorname{tr}\bigl[F(G_{\mu}^{A}\otimes G_{\nu}^{A})\bigr]+\alpha_{E_{A}}\operatorname{tr}(G_{\mu}^{A})\operatorname{tr}(G_{\nu}^{A})\\
    & =\beta_{E_{A}}\operatorname{tr}(G_{\mu}^{A}G_{\nu}^{A})+\alpha_{E_{A}}\operatorname{tr}(G_{\mu}^{A})\operatorname{tr}(G_{\nu}^{A})\\
    & =\beta_{E_{A}}\delta_{\mu\nu}+\alpha_{E_{A}}\operatorname{tr}(G_{\mu}^{A})\operatorname{tr}(G_{\nu}^{A})\\
    & =\begin{cases}
    \beta_{E_{A}}+d_{A}\alpha_{E_{A}}, & \mu=\nu=1\\ 
    \beta_{E_{A}}, & \mu=\nu\neq 1\\
    0, & \mu\neq\nu
    \end{cases}
\end{split}
\end{equation*}
Write $t_{E_{A}}:=\sqrt{1+\frac{d_{A}\alpha_{E_{A}}}{\beta_{E_{A}}}}$, $D_{t_{E_{A}}}:={\rm diag}(t_{E_{A}},1,\cdots,1)$, then $W_{A}^{\mathsf{T}}W_{A}=\beta_{E_{A}}\cdot{\rm diag}(t_{E_{A}}^{2},1,\cdots,1)=\beta_{E_{A}}D_{t_{E_{A}}}^{2}$. Define $O_{A}:=\frac{1}{\sqrt{\beta_{E_{A}}}}W_{A}D_{t_{E_{A}}}^{-1}$, then 
\begin{equation*}
    W_{A}=\sqrt{\beta_{E_{A}}}O_{A}D_{t_{E_{A}}},\enspace O_{A}^{\mathsf{T}}O_{A}=\beta_{E_{A}}^{-1}D_{t_{E_{A}}}^{-1}W_{A}^{\mathsf{T}}W_{A}D_{t_{E_{A}}}^{-1}=\mathbb{I}_{d_{A}^{2}}.
\end{equation*}
Similarly, write $t_{E_{B}}:=\sqrt{1+\frac{d_{B}\alpha_{E_{B}}}{\beta_{E_{B}}}}$, $D_{t_{E_{B}}}:={\rm diag}(t_{E_{B}},1,\cdots,1)$, $O_{B}:=\frac{1}{\sqrt{\beta_{E_{B}}}}W_{B}D_{t_{E_{B}}}^{-1}$, then 
\begin{equation*}
    W_{B}=\sqrt{\beta_{E_{B}}}O_{B}D_{t_{E_{B}}},\enspace O_{B}^{\mathsf{T}}O_{B}=\beta_{E_{B}}^{-1}D_{t_{E_{B}}}^{-1}W_{B}^{\mathsf{T}}W_{B}D_{t_{E_{B}}}^{-1}=\mathbb{I}_{d_{B}^{2}}.
\end{equation*}
Therefore, we have 
\begin{equation}\label{keyEq_pp:geqeLoo}
    \|\mathcal{Q}(\rho)\|_{\rm tr}=\|W_{A}\tau(\rho)W_{B}^{\mathsf{T}}\|_{\rm tr}=\sqrt{\beta_{E_{A}}}\sqrt{\beta_{E_{B}}}\|O_{A}D_{t_{E_{A}}}\tau(\rho)D_{t_{E_{B}}}O_{B}^{\mathsf{T}}\|_{\rm tr}=\sqrt{\beta_{E_{A}}}\sqrt{\beta_{E_{B}}}\|D_{t_{E_{A}}}\tau(\rho)D_{t_{E_{B}}}\|_{\rm tr}.
\end{equation}
Combining this with 
\begin{equation*}
\begin{split}
   & \tau_{\mu,1}=\operatorname{tr}(\rho(G_{\mu}^{A}\otimes G_{1}^{B}))-{\rm tr}(\rho_{A}G_{\mu}^{A}){\rm tr}(\rho_{B}G_{1}^{B})=0,\\
   & \tau_{1,\nu}=\operatorname{tr}(\rho(G_{1}^{A}\otimes G_{\nu}^{B}))-{\rm tr}(\rho_{A}G_{1}^{A}){\rm tr}(\rho_{B}G_{\nu}^{B})=0,
\end{split}
\end{equation*}
we obtain $\|\mathcal{Q}(\rho)\|_{\rm tr}=\sqrt{\beta_{E_{A}}}\sqrt{\beta_{E_{B}}}\|\tau(\rho)\|_{\rm tr}$. According to AM-GM inequality, we have 
\begin{equation*}
    \sqrt{[1-\operatorname{tr}(\rho_{A}^{2})][1-\operatorname{tr}(\rho_{B}^{2})]}\leq\frac{[1-\operatorname{tr}(\rho_{A}^{2})]+[1-\operatorname{tr}(\rho_{B}^{2})]}{2}=1-\frac{\operatorname{tr}(\rho_{A}^{2})+\operatorname{tr}(\rho_{B}^{2})}{2}
\end{equation*}
Using this and $\|\mathcal{Q}(\rho)\|_{\rm tr}=\sqrt{\beta_{E_{A}}}\sqrt{\beta_{E_{B}}}\|\tau(\rho)\|_{\rm tr}$, we can complete the proof.
\end{proof}

\begin{remark}
    The proof of the above proposition actually shows that the conclusion of Theorem \ref{pp:nonlinearlowbound_conical} is {\bf independent of the choice of conical 2-designs}. It also shows that Proposition 3 in Ref.\cite{CMCtncri}, Theorem 1 in Ref.\cite{SCSM} and Theorem 2.1 in Ref.\cite{SCXu} yield the same separability criterion.
\end{remark}

Since $B_{\rm eLOO}(\rho)\geq B_{\rm realign}(\rho)$, Proposition \ref{pp:geqeLOO} immediately implies that the lower bound from our Theorem \ref{pp:nonlinearlowbound_conical} is tighter than the lower bound from realignment \cite{LowBound0} for all bipartite states.\par

Now, we prove that the lower bound from our Theorem \ref{pp:nonlinearlowbound_conical} is always tighter than the bound from Proposition \ref{pp:lowbound_conical}.\par

\begin{proposition}\label{pp:upbound}
    Let $\rho$ be a bipartite state on $\mathcal{H}_{A}\otimes\mathcal{H}_{B}$. If $B(\rho)$ denotes the lower bound of concurrence given by Eq.\eqref{Eq:enlowbound_conical} in Theorem \ref{pp:nonlinearlowbound_conical} and $B_{E_{A},E_{B}}(\rho)$ denotes the lower bound of concurrence given by Eq.\eqref{Eq:lowbound_conical} in Proposition \ref{pp:lowbound_conical}, then $B(\rho)\geq B_{E_{A},E_{B}}(\rho)$.
\end{proposition}
\begin{proof}
    Let $\{G_{\mu}^{A}\}_{\mu=1}^{d_{A}^{2}}$ be an orthonormal basis of Hermitian operators on $\mathcal{H}_{A}$ with $G_{1}=\frac{1}{\sqrt{d_{A}}}\mathbb{I}_{d_{A}}$. Let $\{G_{\nu}^{B}\}_{\nu=1}^{d_{B}^{2}}$ be an orthonormal basis of Hermitian operators on $\mathcal{H}_{B}$ with $G_{1}=\frac{1}{\sqrt{d_{B}}}\mathbb{I}_{d_{B}}$. Define 
   \begin{equation*}
   \begin{split}
       w_{k\mu}^{A}=\operatorname{tr}(E_{k}^{A}G_{\mu}^{A}),\enspace & W_{A}=(w_{k\mu}^{A})_{m_{A}\times d_{A}^{2}},\\
       w_{l\nu}^{B}=\operatorname{tr}(E_{l}^{B}G_{\nu}^{B}),\enspace & W_{B}=(w_{l\nu}^{B})_{m_{B}\times d_{B}^{2}},\\
       K_{\mu\nu}=\operatorname{tr}(\rho(G_{\mu}^{A}\otimes G_{\nu}^{B})),\enspace & \mathcal{K}(\rho)=(K_{\mu\nu})_{d_{A}^{2}\times d_{B}^{2}}.
   \end{split}
   \end{equation*}
   Since $E_{k}^{A}=\sum\limits_{\mu=1}^{d_{A}^{2}}\operatorname{tr}(E_{k}^{A}G_{\mu}^{A})G_{\mu}^{A}$ and $E_{l}^{B}=\sum\limits_{\nu=1}^{d_{B}^{2}}\operatorname{tr}(E_{l}^{B}G_{\nu}^{B})G_{\nu}^{B}$, we have
   \begin{equation*}
   \operatorname{tr}\bigl[\rho(E_{k}^{A}\otimes E_{l}^{B})\bigr]=\sum_{\mu=1}^{d_{A}^{2}}\sum_{\nu=1}^{d_{B}^{2}}\operatorname{tr}(E_{k}^{A}G_{\mu}^{A})\operatorname{tr}(E_{l}^{B}G_{\nu}^{B})\operatorname{tr}\bigl[\rho(G_{\mu}^{A}\otimes G_{\nu}^{B})\bigr] =(W_{A}\mathcal{K}(\rho)W_{B}^{\mathsf{T}})_{kl}.
   \end{equation*}
   Hence $\|\mathcal{P}(\rho)\|_{\rm tr}=\|W_{A}\mathcal{K}(\rho)W_{B}^{\mathsf{T}}\|_{\rm tr}$. Define
   \begin{equation*}
   \begin{split}
    t_{E_{A}}=\sqrt{1+\frac{d_{A}\alpha_{E_{A}}}{\beta_{E_{A}}}},\enspace & t_{E_{B}}=\sqrt{1+\frac{d_{B}\alpha_{E_{B}}}{\beta_{E_{B}}}}\\
    D_{t_{E_{A}}}={\rm diag}(t_{E_{A}},1,\cdots,1),\enspace & D_{t_{E_{B}}}={\rm diag}(t_{E_{B}},1,\cdots,1),\\
    O_{A}=\frac{1}{\sqrt{\beta_{E_{A}}}}W_{A}D_{t_{E_{A}}}^{-1},\enspace & O_{B}=\frac{1}{\sqrt{\beta_{E_{B}}}}W_{B}D_{t_{E_{B}}}^{-1}
   \end{split}
   \end{equation*}
   The proof of Proposition \ref{pp:geqeLOO} shows that
   \begin{equation*}
   \begin{split}
   W_{A}=\sqrt{\beta_{E_{A}}}O_{A}D_{t_{E_{A}}},\enspace O_{A}^{\mathsf{T}}O_{A}=\mathbb{I}_{d_{A}^{2}},\\
   W_{B}=\sqrt{\beta_{E_{B}}}O_{B}D_{t_{E_{B}}},\enspace O_{B}^{\mathsf{T}}O_{B}=\mathbb{I}_{d_{B}^{2}}.
   \end{split}
   \end{equation*}
   Therefore, we have
   \begin{equation}\label{keyEq_pp:upbound}
    \|\mathcal{P}(\rho)\|_{\rm tr}=\|W_{A}\mathcal{K}(\rho)W_{B}^{\mathsf{T}}\|_{\rm tr}=\sqrt{\beta_{E_{A}}}\sqrt{\beta_{E_{B}}}\|O_{A}D_{t_{E_{A}}}\mathcal{K}(\rho)D_{t_{E_{B}}}O_{B}^{\mathsf{T}}\|_{\rm tr}=\sqrt{\beta_{E_{A}}}\sqrt{\beta_{E_{B}}}\|D_{t_{E_{A}}}\mathcal{K}(\rho)D_{t_{E_{B}}}\|_{\rm tr}.
    \end{equation}
    We now decompose $\mathcal{K}(\rho)$ into blocks according to the first basis element. Define 
\begin{equation*}
\begin{split}
    a_{\rho}=\begin{pmatrix} {\rm tr}(\rho_{A}G_{2}^{A})\\ {\rm tr}(\rho_{A}G_{3}^{A})\\ \cdots\\ {\rm tr}(\rho_{A}G_{d_{A}^{2}}^{A}) \end{pmatrix},\enspace 
    & b_{\rho}=\begin{pmatrix} {\rm tr}(\rho_{B}G_{2}^{B})\\ {\rm tr}(\rho_{B}G_{3}^{B})\\ \cdots\\ {\rm tr}(\rho_{B}G_{d_{B}^{2}}^{B}) \end{pmatrix}, \\
    \gamma_{\mu\nu}=\operatorname{tr}\bigl[\rho(G_{\mu+1}^{A}\otimes G_{\nu+1}^{B})\bigr],\enspace 
    & \Gamma(\rho)=(\gamma_{\mu\nu})_{(d_{A}^{2}-1)\times(d_{B}^{2}-1)}.
\end{split}
\end{equation*}
Then 
\begin{equation*}
    \mathcal{K}(\rho)=\begin{pmatrix}\frac{1}{\sqrt{d_{A}d_{B}}} & \frac{1}{\sqrt{d_{A}}}b_{\rho}^{\mathsf{T}}\\ \frac{1}{\sqrt{d_{B}}}a_{\rho} & \Gamma(\rho) \end{pmatrix}.
\end{equation*}
Consequently, we have
\begin{equation*}
\begin{split}
    D_{t_{E_{A}}}\mathcal{K}(\rho)D_{t_{E_{B}}} & =\begin{pmatrix}\frac{1}{\sqrt{d_{A}d_{B}}}t_{E_{A}}t_{E_{B}} & \frac{1}{\sqrt{d_{A}}}t_{E_{A}}b_{\rho}^{\mathsf{T}}\\ \frac{1}{\sqrt{d_{B}}}t_{E_{B}}a_{\rho} & \Gamma(\rho) \end{pmatrix}\\
    & =\begin{pmatrix} \frac{t_{E_{A}}}{\sqrt{d_{A}}}\\ a_{\rho} \end{pmatrix}\left(\frac{t_{E_{B}}}{\sqrt{d_{B}}}, b_{\rho}^{\mathsf{T}}\right)+\begin{pmatrix} 0 & 0\\ 0 & \Gamma(\rho)-a_{\rho}b_{\rho}^{\mathsf{T}} \end{pmatrix}\\
    & =\begin{pmatrix} \frac{t_{E_{A}}}{\sqrt{d_{A}}}\\ a_{\rho} \end{pmatrix}\left(\frac{t_{E_{B}}}{\sqrt{d_{B}}}, b_{\rho}^{\mathsf{T}}\right)+\tau(\rho),
\end{split}
\end{equation*}
where $\tau_{\mu\nu}=\operatorname{tr}(\rho(G_{\mu}^{A}\otimes G_{\nu}^{B}))-{\rm tr}(\rho_{A}G_{\mu}^{A}){\rm tr}(\rho_{B}G_{\nu}^{B})$.\par
Since $\rho_{A}=\sum\limits_{\mu=1}^{d_{A}^{2}}\operatorname{tr}(\rho_{A}G_{\mu}^{A})G_{\mu}^{A}$ and $\rho_{B}=\sum\limits_{\mu=1}^{d_{B}^{2}}\operatorname{tr}(\rho_{B}G_{\mu}^{B})G_{\mu}^{B}$, we have
\begin{equation*}
    \operatorname{tr}(\rho_{A}^{2})=\frac{1}{d_{A}}+\|a_{\rho}\|^{2},\enspace  \operatorname{tr}(\rho_{B}^{2})=\frac{1}{d_{B}}+\|b_{\rho}\|^{2}.
\end{equation*}
Hence 
\begin{equation*}
\begin{split}
   \|D_{t_{E_{A}}}\mathcal{K}(\rho)D_{t_{E_{B}}}\|_{\rm tr} 
   & \leq\left\|\begin{pmatrix} \frac{t_{E_{A}}}{\sqrt{d_{A}}}\\ a_{\rho} \end{pmatrix}\left(\frac{t_{E_{B}}}{\sqrt{d_{B}}}, b_{\rho}^{\mathsf{T}}\right)\right\|_{\rm tr}+\|\tau(\rho)\|_{\rm tr}\\
   & =\|\tau(\rho)\|_{\rm tr}+\sqrt{\left(\frac{t_{E_{A}}^{2}}{d_{A}}+\|a_{\rho}\|^{2}\right)\left(\frac{t_{E_{B}}^{2}}{d_{B}}+\|b_{\rho}\|^{2}\right)}\\
   & =\|\tau(\rho)\|_{\rm tr}+\sqrt{\left(\frac{\alpha_{E_{A}}}{\beta_{E_{A}}}+\operatorname{tr}(\rho_{A}^{2})\right)\left(\frac{\alpha_{E_{B}}}{\beta_{E_{B}}}+\operatorname{tr}(\rho_{B}^{2})\right)}.
\end{split}
\end{equation*}
Combining this with Eq.\eqref{keyEq_pp:upbound} and Eq.\eqref{keyEq_pp:geqeLoo}, we obtain
\begin{equation*}
    \|\mathcal{P}(\rho)\|_{\rm tr}-\|\mathcal{Q}(\rho)\|_{\rm tr}\leq \sqrt{\left[\alpha_{E_{A}}+\beta_{E_{A}}\operatorname{tr}(\rho_{A}^{2})\right]\left[\alpha_{E_{B}}+\beta_{E_{B}}\operatorname{tr}(\rho_{B}^{2})\right]}.
\end{equation*}
For all $x,y\in [0,1]$, a direct calculation gives
\begin{equation*}
\begin{split}
    & (\alpha_{E_{A}}+\beta_{E_{A}})(\alpha_{E_{B}}+\beta_{E_{B}})-(\alpha_{E_{A}}+\beta_{E_{A}}x)(\alpha_{E_{B}}+\beta_{E_{B}}y)-\beta_{E_{A}}\beta_{E_{B}}(1-x)(1-y)\\
    & =\alpha_{E_{A}}\beta_{E_{B}}(1-y)+\alpha_{E_{B}}\beta_{E_{A}}(1-x)+\beta_{E_{A}}\beta_{E_{B}}(x+y-2xy)\\
    & =\alpha_{E_{A}}\beta_{E_{B}}(1-y)+\alpha_{E_{B}}\beta_{E_{A}}(1-x)+\beta_{E_{A}}\beta_{E_{B}}[x(1-y)+y(1-x)]\\
    & =\beta_{E_{B}}(1-y)(\alpha_{E_{A}}+\beta_{E_{A}}x)+\beta_{E_{A}}(1-x)(\alpha_{E_{B}}+\beta_{E_{B}}y).
\end{split}
\end{equation*}
Combining this with AM-GM inequality, we have 
\begin{equation*}
    \left(\sqrt{(\alpha_{E_{A}}+\beta_{E_{A}}x)(\alpha_{E_{B}}+\beta_{E_{B}}y)}+\sqrt{\beta_{E_{A}}\beta_{E_{B}}(1-x)(1-y)}\right)^{2}\leq (\alpha_{E_{A}}+\beta_{E_{A}})(\alpha_{E_{B}}+\beta_{E_{B}}).
\end{equation*}
Taking $x=\operatorname{tr}(\rho_{A}^{2})$ and $y=\operatorname{tr}(\rho_{B}^{2})$, we obtain 
\begin{equation*}
    \sqrt{[\alpha_{E_{A}}+\beta_{E_{A}}\operatorname{tr}(\rho_{A}^{2})][\alpha_{E_{B}}+\beta_{E_{B}}\operatorname{tr}(\rho_{B}^{2})]}+\sqrt{\beta_{E_{A}}\beta_{E_{B}}[1-\operatorname{tr}(\rho_{A}^{2})][1-\operatorname{tr}(\rho_{B}^{2})]}\leq \sqrt{\alpha_{E_{A}}+\beta_{E_{A}}}\sqrt{\alpha_{E_{B}}+\beta_{E_{B}}}.
\end{equation*}
Therefore
\begin{equation*}
\begin{split}
    \|\mathcal{P}(\rho)\|_{\rm tr}-\|\mathcal{Q}(\rho)\|_{\rm tr} & \leq \sqrt{\left[\alpha_{E_{A}}+\beta_{E_{A}}\operatorname{tr}(\rho_{A}^{2})\right]\left[\alpha_{E_{B}}+\beta_{E_{B}}\operatorname{tr}(\rho_{B}^{2})\right]}\\
    & \leq \sqrt{\alpha_{E_{A}}+\beta_{E_{A}}}\sqrt{\alpha_{E_{B}}+\beta_{E_{B}}}-\sqrt{\beta_{E_{A}}\beta_{E_{B}}[1-\operatorname{tr}(\rho_{A}^{2})][1-\operatorname{tr}(\rho_{B}^{2})]}.
\end{split}
\end{equation*}
Using the above inequality, we can complete the proof.
\end{proof}

\begin{remark}
    According to Eq.\eqref{keyEq_pp:upbound}, we can immediately obtain that the separability criterion proposed in Ref.\cite{Sarbicki1} recovers all of the criteria given in Refs.\cite{ESIC,EGSIC,ESM,EGSM}. 
\end{remark}

Proposition \ref{pp:upbound} shows that there exists a lower bound tighter than the one provided by Proposition \ref{pp:lowbound_conical}. This observation is connected with the motivation behind the conjecture in Ref.\cite{HFWang}. Indeed, we provide a proof of this conjecture in Appendix \ref{Appendix:Comparability}.\par 

Finally, we give some examples to illustrate the advantages of the lower bound from Theorem \ref{pp:nonlinearlowbound_conical}.\par

\begin{example}\label{ex:counter_upbound}
    Consider the following $2\otimes 3$ state, 
    \begin{equation}
        \sigma=\frac{1}{4}\ket{\chi}\bra{\chi}+\frac{3}{4}\ket{\eta}\bra{\eta},
    \end{equation}
    where $\ket{\chi}=\frac{\ket{00}+\sqrt{3}\ket{11}}{2}$ and $\ket{\eta}=\ket{0}\otimes(\cos\frac{\pi}{32}\ket{1}+\sin\frac{\pi}{32}\ket{2})$. From our Theorem \ref{pp:nonlinearlowbound_conical}, we have $C(\sigma)\geq 0.062429$. According to the bound given by Eq.\eqref{Eq:enlowbound_LOO}, we have $C(\sigma)\geq 0.041266$. By using conical 2-designs given in Appendix \ref{Appendix example} and Proposition \ref{pp:lowbound_conical}, we obtain $C(\sigma)\geq 0.058445$. Hence, the bound from our Theorem \ref{pp:nonlinearlowbound_conical} is better.\par
    Next we consider a state by mixing $\sigma$ with white noise,
    \begin{equation}
        \rho_{q}=q\sigma+\frac{1-q}{6}\mathbb{I}_{6}.
    \end{equation}
    In Fig.\ref{fig1}, the red curve is the lower bound of $C(\rho_{q})$ from our Theorem \ref{pp:nonlinearlowbound_conical}, which shows that $\rho_{q}$ is entangled for $0.950275\leq q\leq 1$. The green curve is the lower bound of $C(\rho_{q})$ from Proposition \ref{pp:lowbound_conical} based on conical 2-designs given in Appendix \ref{Appendix example}, which shows that $\rho_{q}$ is entangled for $0.953195\leq q\leq 1$. The purple curve is the lower bound given by Eq.\eqref{Eq:enlowbound_LOO}, which shows that $\rho_{q}$ is entangled for $0.962060\leq q\leq 1$. This indicates that our Theorem \ref{pp:nonlinearlowbound_conical} detects more entangled states in this example. 
    \begin{figure}[h]
    	\includegraphics[width=10cm]{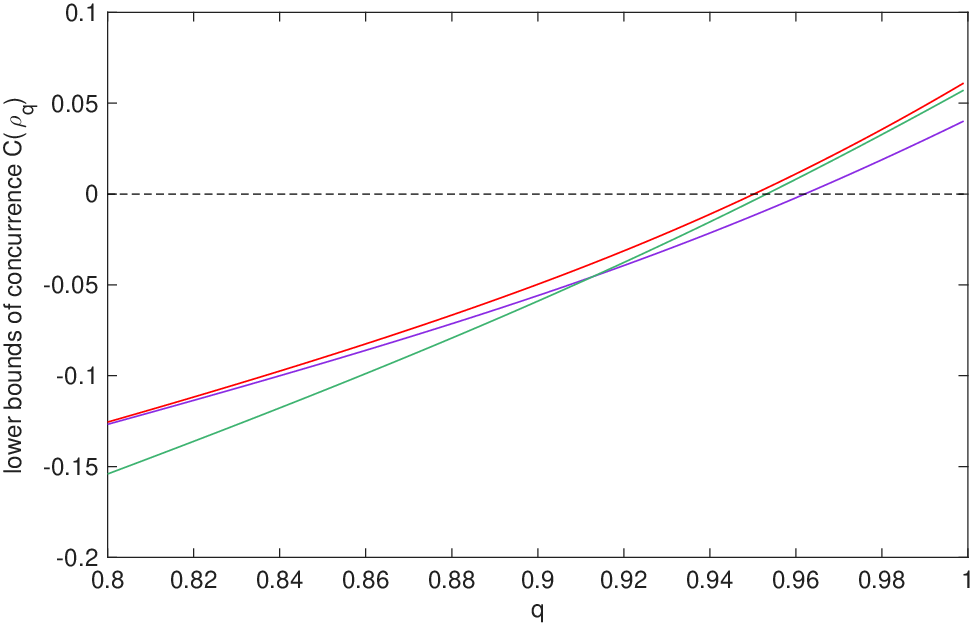}
    	\caption{Red curve is the lower bound of $C(\rho_{q})$ from our Theorem \ref{pp:nonlinearlowbound_conical}. Green curve is the lower bound of $C(\rho_{q})$ from Proposition \ref{pp:lowbound_conical} based on conical 2-designs given in Appendix \ref{Appendix example}. Purple curve is the lower bound of $C(\rho_{q})$ from Eq.(24) in Ref.\cite{LBLOO}.}\label{fig1}
    \end{figure}
\end{example}

\begin{example}
    Consider the mixture of the bound entangled state proposed by Horodecki\cite{example2},
	\begin{equation*}
		\rho_{\tau}=\dfrac{1}{1+8\tau}
		\begin{pmatrix}
			\tau & 0 & 0 & 0 & \tau & 0 & 0 & 0 & \tau\\
			0 & \tau & 0 & 0 & 0 & 0 & 0 & 0 & 0\\
			0 & 0 & \tau & 0 & 0 & 0 & 0 & 0 & 0\\
			0 & 0 & 0 & \tau & 0 & 0 & 0 & 0 & 0\\
			\tau & 0 & 0 & 0 & \tau & 0 & 0 & 0 & \tau\\
			0 & 0 & 0 & 0 & 0 & \tau & 0 & 0 & 0\\
			0 & 0 & 0 & 0 & 0 & 0 & \frac{1+\tau}{2} & 0 & \frac{\sqrt{1-\tau^{2}}}{2}\\
			0 & 0 & 0 & 0 & 0 & 0 & 0 & \tau & 0\\
			\tau & 0 & 0 & 0 & \tau & 0 & \frac{\sqrt{1-\tau^{2}}}{2} & 0 & \frac{1+\tau}{2}
		\end{pmatrix},\enspace 0<\tau<1,
	\end{equation*}
    and the $9\times 9$ identity matrix $I_{9}$,
    \begin{equation*}
    	\rho(\tau,q)=q\rho_{\tau}+\frac{1-q}{9}\mathbb{I}_{9}.
    \end{equation*}
    In Fig.\ref{fig2}, the red curve is the lower bound of $C(\rho(\tau,0.995))$ from our Theorem \ref{pp:nonlinearlowbound_conical}, which shows that $\rho(\tau,0.995)$ is entangled for $0.097794\leq\tau\leq 0.458371$. The orange curve is the lower bound of $C(\rho(\tau,0.995))$ from Theorem 2 in Ref.\cite{HFWang} by using an $(8,2)$-POVM and taking $\mu=(0.47,-0.91)^{\mathsf{T}},\nu=(-0.97,-0.02)^{\mathsf{T}}$. The green curve is the lower bound of $C(\rho(\tau,0.995))$ from Theorem in Ref.\cite{LBSM} by using an $(8,2)$-POVM.
    \begin{figure}[h]
    	\includegraphics[width=10cm]{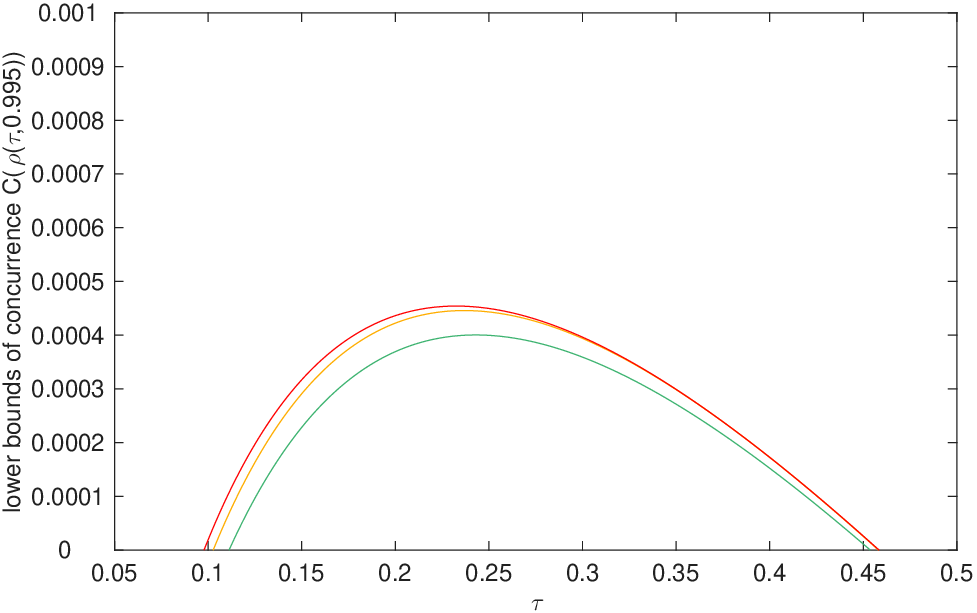}
    	\caption{Red curve is the lower bound of $C(\rho(\tau,0.995))$ from our Theorem \ref{pp:nonlinearlowbound_conical}. Orange curve is the lower bound of $C(\rho(\tau,0.995))$ from Theorem 2 in Ref.\cite{HFWang}. Green curve is the lower bound of $C(\rho(\tau,0.995))$ from Theorem in Ref.\cite{LBSM}.}\label{fig2}
    \end{figure}
\end{example}

\section{Conclusion and discussions}\label{Sec:concl+discu}
We have derived a nonlinear lower bound of concurrence by using conical 2-designs. Compared with the lower bounds introduced in Refs.\cite{LBLUR,LBLOO,LBSM,LBGSM,LBGEM}, this bound is proved to be tighter for all bipartite states. In fact, this bound is independent of the choice of conical 2-designs. Since some well-known quantum measurements are conical 2-designs, this bound can be experimentally accessed without full state reconstruction.\par

Since the lower bound from Theorem \ref{pp:nonlinearlowbound_conical} is always tighter than several existing lower bounds, it should be regarded as a candidate lower bound for comparison with any new lower bound proposed in future research. Several questions remain open. First, apart from the isotropic states, it remains unknown for which mixed states the inequality in Theorem \ref{pp:nonlinearlowbound_conical} is saturated. Second, a natural question is how to obtain other nonlinear lower bounds of concurrence. Finally, it would be interesting to extend our method to multipartite scenarios.\par

\bigskip
\noindent{\bf Acknowledgements.} 
This work is supported by the National Natural Science Foundation of China (NSFC) under Grant No.12471427. In addition, we thank Shao-Ming Fei for facilitating this collaboration.\par

\medskip
\noindent\textbf{AI Statement.}
The authors used Kimi K3 to assist with language polishing. Some proof ideas for Theorem \ref{pp:nonlinearlowbound_conical} arose from Wang's interactions with Kimi K3. The initial proof idea of Proposition \ref{pp:geqeLOO} and the results in Appendix \ref{Appendix:Comparability} were developed by Ma and Zhang with the assistance of an orchestration system combining OpenAI’s ChatGPT and Codex with Anthropic’s Claude. All mathematical statements and proofs were independently verified by the authors, who take responsibility for the final manuscript.\par

\begin{appendices}
\section{The proof of Proposition \ref{pp:lowbound_conical} }\label{Appendix pp:lowbound_conical}
{\bf The proof of Proposition \ref{pp:lowbound_conical} }: Let $\{p_i,\ket{\psi_i}\}$ be an optimal pure state decomposition of $\rho$ such that $C(\rho)=\sum\limits_{i}p_{i}C(\ket{\psi_i})$. Noting that $\sum\limits_{i}p_{i}\|\mathcal{P}(\ket{\psi_{i}}\bra{\psi_{i}})\|_{\rm tr}\geq \|\mathcal{P}(\rho)\|_{\rm tr}$ by the convex property of the trace norm, we only need to prove the proposition for the case of pure states $\ket{\psi}\in \mathcal{H}_{A}\otimes \mathcal{H}_{B}$,
    \begin{equation*}
     C(\ket{\psi})\geq (\sqrt{\beta_{E_{A}}}\sqrt{\beta_{E_{B}}})^{-1}\sqrt{\frac{2}{d(d-1)}}\left(\|\mathcal{P}(\ket{\psi}\bra{\psi})\|_{\rm tr}-\sqrt{\beta_{E_{A}}+\alpha_{E_{A}}}\sqrt{\beta_{E_{B}}+\alpha_{E_{B}}}\right).
    \end{equation*}
    By the Schmidt decomposition, there exists a positive integer $r\leq d$,  and orthonormal bases $\{\ket{e_{i}}\}_{i=1}^{d_{A}}$ in $\mathcal{H}_{A}$ and $\{\ket{f_{j}}\}_{j=1}^{d_{B}}$ in $\mathcal{H}_{B}$ such that $\ket{\psi}=\sum\limits_{i=1}^{r}\lambda_{i}\ket{e_{i}}\otimes\ket{f_{i}}$, where $\lambda_{i}>0$ and $\sum\limits_{i=1}^{r}\lambda_{i}^{2}=1$. Define $\ket{u_{ij}}=\sum\limits_{k=1}^{m_{A}}\braket{e_j|E_{k}^{A}|e_{i}}\ket{h_{k}}$, $\ket{v_{ij}}=\sum\limits_{l=1}^{m_{B}}\braket{f_j|E_{l}^{B}|f_{i}}\ket{w_{l}}$, and $\sigma=\sum\limits_{i=1}^{r}\lambda_{i}^{2}\ket{e_{i}f_{i}}\bra{e_{i}f_{i}}$. By direct calculation, we have
    \begin{equation*}
    \begin{split}
        \mathcal{P}(\ket{\psi}\bra{\psi}) & =\sum\limits_{i=1}^{r}\sum\limits_{j=1}^{r}\lambda_{i}\lambda_{j}\ket{u_{ij}}\bra{\bar{v}_{ij}},\\
        \mathcal{P}(\sigma)& =\sum\limits_{i=1}^{r}\lambda_{i}^{2}\ket{u_{ii}}\bra{\bar{v}_{ii}},\\
         \mathcal{P}(\ket{\psi}\bra{\psi})-\mathcal{P}(\sigma) & =\sum\limits_{i\neq j}\lambda_{i}\lambda_{j}\ket{u_{ij}}\bra{\bar{v}_{ij}},
    \end{split}
    \end{equation*}
    where $\ket{\bar{v}_{ij}}=\sum\limits_{l=1}^{m_{B}}\overline{\braket{f_{j}|E_{l}^{B}|f_i}}\ket{w_{l}}$ with $\overline{\braket{f_{j}|E_{l}^{B}|f_i}}$ standing for complex conjugation of $\braket{f_{j}|E_{l}^{B}|f_i}$.\par
    Since $\sum\limits_{k=1}^{m_{A}}E_{k}^{A}\otimes E_{k}^{A}=\alpha_{E_{A}}I+\beta_{E_{A}}F$, we have 
    \begin{equation}\label{011}
    \braket{u_{ij}|u_{i^{\prime}j^{\prime}}}
    =\braket{e_{i}e_{j^{\prime}}|\sum\limits_{k=1}^{m_{A}}E_{k}^{A}\otimes E_{k}^{A}|e_{j}e_{i^{\prime}}}=\beta_{E_{A}}\delta_{ii^{\prime}}\delta_{jj^{\prime}}
    +\alpha_{E_{A}}\delta_{ij}\delta_{i^{\prime}j^{\prime}}.
    \end{equation}
    Similarly, due to $\sum\limits_{l=1}^{m_{B}}E_{l}^{B}\otimes E_{l}^{B}=\alpha_{E_{B}}I+\beta_{E_{B}}F$, we have $\braket{v_{ij}|v_{i^{\prime}j^{\prime}}}=\beta_{E_{B}}\delta_{ii^{\prime}}\delta_{jj^{\prime}}+\alpha_{E_{B}}\delta_{ij}\delta_{i^{\prime}j^{\prime}}\in\mathbb{R}$. With help of this and $\braket{\overline{v}_{ij}|\overline{v}_{i^{\prime}j^{\prime}}}
    =\overline{\braket{v_{ij}|v_{i^{\prime}j^{\prime}}}}$, we obtain 
    \begin{equation}\label{012}
    \braket{\overline{v}_{ij}|\overline{v}_{i^{\prime}j^{\prime}}}
    =\beta_{E_{B}}\delta_{ii^{\prime}}\delta_{jj^{\prime}}
    +\alpha_{E_{B}}\delta_{ij}\delta_{i^{\prime}j^{\prime}}.
    \end{equation}
    Therefore, both $\{\ket{u_{ij}}|i\neq j\}$ and $\{\ket{\overline{v}_{ij}}|i\neq j\}$ are orthogonal sets. So we have
    \begin{equation*}
        [\mathcal{P}(\ket{\psi}\bra{\psi})-\mathcal{P}(\sigma)]^{\dagger}[\mathcal{P}(\ket{\psi}\bra{\psi})-\mathcal{P}(\sigma)]=\sum\limits_{i\neq j}(\lambda_{i}\lambda_{j})^{2}\braket{u_{ij}|u_{ij}}\ket{\bar{v}_{ij}}\bra{\bar{v}_{ij}}.
    \end{equation*}
    Hence, 
    \begin{equation}
        \|\mathcal{P}(\ket{\psi}\bra{\psi})-\mathcal{P}(\sigma)\|_{\rm tr}=\sum\limits_{i\neq j}\lambda_{i}\lambda_{j}\sqrt{\braket{u_{ij}|u_{ij}}}\sqrt{\braket{\bar{v}_{ij}|\bar{v}_{ij}}}=2\sqrt{\beta_{E_{A}}}\sqrt{\beta_{E_{B}}}\sum\limits_{i<j}\lambda_{i}\lambda_{j},
    \end{equation}
    where the last equality is from (\ref{011}) and (\ref{012}). On the other hand, we can see that
    \begin{equation*}
        \mathcal{P}(\ket{e_{i}f_{i}}\bra{e_{i}f_{i}})^{\dagger}\mathcal{P}(\ket{e_{i}f_{i}}\bra{e_{i}f_{i}})=(\ket{u_{ii}}\bra{\bar{v}_{ii}})^{\dagger}(\ket{u_{ii}}\bra{\bar{v}_{ii}})=\braket{u_{ii}|u_{ii}}\ket{\bar{v}_{ii}}\bra{\bar{v}_{ii}}
    \end{equation*}
    Hence,
    \begin{equation}
        \|\mathcal{P}(\sigma)\|_{\rm tr}\leq\sum_{i=1}^{r}\lambda_{i}^{2}\|\mathcal{P}(\ket{e_{i}f_{i}}\bra{e_{i}f_{i}})\|_{\rm tr}=\sum\limits_{i=1}^{r}\lambda_{i}^{2}\sqrt{\braket{u_{ii}|u_{ii}}}\sqrt{\braket{\bar{v}_{ii}|\bar{v}_{ii}}}=\sqrt{\beta_{E_{A}}+\alpha_{E_{A}}}\sqrt{\beta_{E_{B}}+\alpha_{E_{B}}}.
    \end{equation}
    Consequently, we have 
    \begin{equation}
    \begin{split}
        \|\mathcal{P}(\ket{\psi}\bra{\psi})\|_{\rm tr} & \leq \|\mathcal{P}(\sigma)\|_{\rm tr}+\|\mathcal{P}(\ket{\psi}\bra{\psi})-\mathcal{P}(\sigma)\|_{\rm tr}\\
        & \leq \sqrt{\beta_{E_{A}}+\alpha_{E_{A}}}\sqrt{\beta_{E_{B}}+\alpha_{E_{B}}}+2\sqrt{\beta_{E_{A}}}\sqrt{\beta_{E_{B}}}\sum\limits_{i<j}\lambda_{i}\lambda_{j}.
    \end{split}
    \end{equation}
    Combining this with $C(\ket{\psi})\geq 2\sqrt{\dfrac{2}{d(d-1)}}\sum\limits_{i<j}\lambda_{i}\lambda_{j}$ \cite{LowBound0}, we can finish the proof. \qed

\section{The proof of Theorem \ref{pp:nonlinearlowbound_conical}}\label{Appendix:thm}
{\bf The proof of Theorem \ref{pp:nonlinearlowbound_conical}}: We divide the proof into two cases \textbf{I} and \textbf{II}, according to whether $\rho$ is a pure state.\par
    \noindent
    {\bf Case \Rmnum{1}}: Consider the case where $\rho$ is a pure state. Assume without loss of generality that $\rho=\ket{\psi}\bra{\psi}$ where $\ket{\psi}\in\mathcal{H}_{A}\otimes \mathcal{H}_{B}$. By the Schmidt decomposition, there exists a positive integer $r\leq d$,  and orthonormal bases $\{\ket{e_{i}}\}_{i=1}^{d_{A}}$ in $\mathcal{H}_{A}$ and $\{\ket{f_{j}}\}_{j=1}^{d_{B}}$ in $\mathcal{H}_{B}$ such that $\ket{\psi}=\sum\limits_{i=1}^{r}\lambda_{i}\ket{e_{i}}\otimes\ket{f_{i}}$, where $\lambda_{i}>0$ and $\sum\limits_{i=1}^{r}\lambda_{i}^{2}=1$. Define $\ket{u_{ij}}=\sum\limits_{k=1}^{m_{A}}\braket{e_j|E_{k}^{A}|e_{i}}\ket{h_{k}}$, $\ket{v_{ij}}=\sum\limits_{l=1}^{m_{B}}\braket{f_j|E_{l}^{B}|f_{i}}\ket{w_{l}}$. A direct calculation gives
    \begin{equation*}
    \begin{split}
    \mathcal{Q}(\ket{\psi}\bra{\psi}) & =\sum\limits_{i\neq j}\lambda_{i}\lambda_{j}\ket{u_{ij}}\bra{\bar{v}_{ij}}+\sum\limits_{i=1}^{r}\lambda_{i}^{2}\ket{u_{ii}}\bra{\bar{v}_{ii}}-\sum\limits_{i=1}^{r}\sum\limits_{j=1}^{r}\lambda_{i}^{2}\lambda_{j}^{2}\ket{u_{ii}}\bra{\bar{v}_{jj}}\\
    & =\sum\limits_{i\neq j}\lambda_{i}\lambda_{j}\ket{u_{ij}}\bra{\bar{v}_{ij}}+\sum\limits_{i=1}^{r}\lambda_{i}^{2}\ket{u_{ii}}\left(\bra{\bar{v}_{ii}}-\sum\limits_{j=1}^{r}\lambda_{j}^{2}\bra{\bar{v}_{jj}}\right),
    \end{split}
    \end{equation*}
    where $\ket{\bar{v}_{ij}}=\sum\limits_{l=1}^{m_{B}}\overline{\braket{f_{j}|E_{l}^{B}|f_i}}\ket{w_{l}}$ with $\overline{\braket{f_{j}|E_{l}^{B}|f_i}}$ standing for complex conjugation of $\braket{f_{j}|E_{l}^{B}|f_i}$.\par
    Define $\ket{x_{i}}=\ket{u_{ii}}-\sum\limits_{j=1}^{r}\lambda_{j}^{2}\ket{u_{jj}}$, $\ket{y_{i}}=\ket{\bar{v}_{ii}}-\sum\limits_{j=1}^{r}\lambda_{j}^{2}\ket{\bar{v}_{jj}}$. Since $\sum\limits_{i=1}^{r}\lambda_{i}^{2}=1$, we have
    \begin{equation}\label{Eq:vanish_equality}
    \sum\limits_{i=1}^{r}\lambda_{i}^{2}\ket{y_{i}}
    =\sum\limits_{i=1}^{r}\lambda_{i}^{2}\ket{\bar{v}_{ii}}-\sum\limits_{i=1}^{r}\lambda_{i}^{2}\sum\limits_{j=1}^{r}\lambda_{j}^{2}\ket{\bar{v}_{jj}}=0.
    \end{equation}
    Using Eq.\eqref{Eq:vanish_equality}, we obtain
    \begin{equation}\label{Eq:two_item}
    \begin{split}
    \mathcal{Q}(\ket{\psi}\bra{\psi}) & =\sum\limits_{i\neq j}\lambda_{i}\lambda_{j}\ket{u_{ij}}\bra{\bar{v}_{ij}}+\sum\limits_{i=1}^{r}\lambda_{i}^{2}\ket{u_{ii}}\bra{y_{i}}\\
    & =\sum\limits_{i\neq j}\lambda_{i}\lambda_{j}\ket{u_{ij}}\bra{\bar{v}_{ij}}+\sum\limits_{i=1}^{r}\lambda_{i}^{2}\left(\ket{u_{ii}}-\sum\limits_{j=1}^{r}\lambda_{j}^{2}\ket{u_{jj}}\right)\bra{y_{i}}+\sum\limits_{i=1}^{r}\sum\limits_{j=1}^{r}\lambda_{i}^{2}\ket{u_{jj}}\bra{y_{i}}\\
    & =\sum\limits_{i\neq j}\lambda_{i}\lambda_{j}\ket{u_{ij}}\bra{\bar{v}_{ij}}+\sum\limits_{i=1}^{r}\lambda_{i}^{2}\ket{x_{i}}\bra{y_{i}}.
    \end{split}
    \end{equation}\par
    Since $\sum\limits_{k=1}^{m_{A}}E_{k}^{A}\otimes E_{k}^{A}=\alpha_{E_{A}}I+\beta_{E_{A}}F$, we have 
    \begin{equation}\label{Eq:inproduct_designA}
    \begin{split}
    \braket{u_{ij}|u_{i^{\prime}j^{\prime}}} & =\sum\limits_{k,l=1}^{m_{A}}\overline{\braket{e_{j}|E_{k}^{A}|e_{i}}}\braket{e_{j^{\prime}}|E_{l}^{A}|e_{i^{\prime}}}\braket{h_{k}|h_{l}}=\sum\limits_{k=1}^{m_{A}}\braket{e_{i}|E_{k}^{A}|e_{j}}\braket{e_{j^{\prime}}|E_{l}^{A}|e_{i^{\prime}}}\\
    & =\braket{e_{i}e_{j^{\prime}}|\sum\limits_{k=1}^{m_{A}}E_{k}^{A}\otimes E_{k}^{A}|e_{j}e_{i^{\prime}}}=\beta_{E_{A}}\delta_{ii^{\prime}}\delta_{jj^{\prime}}
    +\alpha_{E_{A}}\delta_{ij}\delta_{i^{\prime}j^{\prime}}.
    \end{split}
    \end{equation}

    Similarly, due to $\sum\limits_{l=1}^{m_{B}}E_{l}^{B}\otimes E_{l}^{B}=\alpha_{E_{B}}I+\beta_{E_{B}}F$, we have $\braket{v_{ij}|v_{i^{\prime}j^{\prime}}}=\beta_{E_{B}}\delta_{ii^{\prime}}\delta_{jj^{\prime}}+\alpha_{E_{B}}\delta_{ij}\delta_{i^{\prime}j^{\prime}}\in\mathbb{R}$. With help of this and $\braket{\overline{v}_{ij}|\overline{v}_{i^{\prime}j^{\prime}}}
    =\overline{\braket{v_{ij}|v_{i^{\prime}j^{\prime}}}}$, we obtain 
    \begin{equation}\label{Eq:inproduct_designB}
    \braket{\overline{v}_{ij}|\overline{v}_{i^{\prime}j^{\prime}}}
    =\beta_{E_{B}}\delta_{ii^{\prime}}\delta_{jj^{\prime}}
    +\alpha_{E_{B}}\delta_{ij}\delta_{i^{\prime}j^{\prime}}.
    \end{equation} 
    Therefore, both $\{\ket{u_{ij}}|i\neq j\}$ and $\{\ket{\overline{v}_{ij}}|i\neq j\}$ are orthogonal sets. So we have
    \begin{equation*}
        \left(\sum\limits_{i\neq j}\lambda_{i}\lambda_{j}\ket{u_{ij}}\bra{\bar{v}_{ij}}\right)^{\dagger}\left(\sum\limits_{i\neq j}\lambda_{i}\lambda_{j}\ket{u_{ij}}\bra{\bar{v}_{ij}}\right)=\sum\limits_{i\neq j}(\lambda_{i}\lambda_{j})^{2}\braket{u_{ij}|u_{ij}}\ket{\bar{v}_{ij}}\bra{\bar{v}_{ij}}.
    \end{equation*}
    Hence, 
    \begin{equation}\label{Eq:First_item}
        \left\|\sum\limits_{i\neq j}\lambda_{i}\lambda_{j}\ket{u_{ij}}\bra{\bar{v}_{ij}}\right\|_{\rm tr}=\sum\limits_{i\neq j}\lambda_{i}\lambda_{j}\sqrt{\braket{u_{ij}|u_{ij}}}\sqrt{\braket{\bar{v}_{ij}|\bar{v}_{ij}}}=2\sqrt{\beta_{E_{A}}}\sqrt{\beta_{E_{B}}}\sum\limits_{i<j}\lambda_{i}\lambda_{j},
    \end{equation}
    where the last equality is from (\ref{Eq:inproduct_designA}) and (\ref{Eq:inproduct_designB}).\par
    According to Eq.\eqref{Eq:inproduct_designA} and $\sum\limits_{i=1}^{r}\lambda_{i}^{2}=1$, we have
    \begin{equation}\label{Eq:x_inproduct}
    \begin{split}
        \braket{x_{i}|x_{j}} & =\braket{u_{ii}|u_{jj}}-\sum\limits_{t=1}^{r}\lambda_{t}^{2}\braket{u_{ii}|u_{tt}}-\sum\limits_{s=1}^{r}\lambda_{s}^{2}\braket{u_{ss}|u_{jj}}+\sum\limits_{s=1}^{r}\sum\limits_{t=1}^{r}\lambda_{s}^{2}\lambda_{t}^{2}\braket{u_{ss}|u_{tt}}\\
        & =\beta_{E_{A}}\left(\delta_{ij}-\lambda_{i}^{2}-\lambda_{j}^{2}+\sum\limits_{s=1}^{r}\lambda_{s}^{4}\right).
    \end{split}
    \end{equation}
    Similarly, according to Eq.\eqref{Eq:inproduct_designB} and $\sum\limits_{i=1}^{r}\lambda_{i}^{2}=1$, we have
    \begin{equation}\label{Eq:y_inproduct}
        \braket{y_{i}|y_{j}}=\beta_{E_{B}}\left(\delta_{ij}-\lambda_{i}^{2}-\lambda_{j}^{2}+\sum\limits_{s=1}^{r}\lambda_{s}^{4}\right).
    \end{equation}
    Write $D:=\sum\limits_{i=1}^{r}\lambda_{i}^{2}\ket{x_{i}}\bra{y_{i}}$. Using Eq.\eqref{Eq:x_inproduct} and Eq.\eqref{Eq:vanish_equality}, we obtain
    \begin{equation*}
    \begin{split}
    D^{\dagger}D & =\sum\limits_{i=1}^{r}\sum\limits_{j=1}^{r}\lambda_{i}^{2}\lambda_{j}^{2}\braket{x_{i}|x_{j}}\ket{y_{i}}\bra{y_{j}}\\
    & =\beta_{E_{A}}\Biggl(\sum\limits_{i=1}^{r}\lambda_{i}^{4}\ket{y_{i}}\bra{y_{i}}-\sum\limits_{i=1}^{r}\sum\limits_{j=1}^{r}\lambda_{i}^{4}\lambda_{j}^{2}\ket{y_{i}}\bra{y_{j}}\\
    & \qquad -\sum\limits_{i=1}^{r}\sum\limits_{j=1}^{r}\lambda_{i}^{2}\lambda_{j}^{4}\ket{y_{i}}\bra{y_{j}}+\Biggl(\sum\limits_{s=1}^{r}\lambda_{s}^{4}\Biggr)\Biggl(\sum\limits_{i=1}^{r}\sum\limits_{j=1}^{r}\lambda_{i}^{2}\lambda_{j}^{2}\ket{y_{i}}\bra{y_{j}}\Biggr)\Biggr)\\
    & =\beta_{E_{A}}\sum\limits_{i=1}^{r}\lambda_{i}^{4}\ket{y_{i}}\bra{y_{i}}.
    \end{split}
    \end{equation*}
    Define $S=\sum\limits_{i=1}^{r}\lambda_{i}^{2}\ket{y_{i}}\bra{y_{i}}$. Using Eq.\eqref{Eq:y_inproduct} and Eq.\eqref{Eq:vanish_equality}, we obtain
    \begin{equation*}
    \begin{split}
    S^{2} & =\sum\limits_{i=1}^{r}\sum\limits_{j=1}^{r}\lambda_{i}^{2}\lambda_{j}^{2}\braket{y_{i}|y_{j}}\ket{y_{i}}\bra{y_{j}}\\
    & =\beta_{E_{B}}\Biggl(\sum\limits_{i=1}^{r}\lambda_{i}^{4}\ket{y_{i}}\bra{y_{i}}-\sum\limits_{i=1}^{r}\sum\limits_{j=1}^{r}\lambda_{i}^{4}\lambda_{j}^{2}\ket{y_{i}}\bra{y_{j}}\\
    & \qquad -\sum\limits_{i=1}^{r}\sum\limits_{j=1}^{r}\lambda_{i}^{2}\lambda_{j}^{4}\ket{y_{i}}\bra{y_{j}}+\Biggl(\sum\limits_{s=1}^{r}\lambda_{s}^{4}\Biggr)\Biggl(\sum\limits_{i=1}^{r}\sum\limits_{j=1}^{r}\lambda_{i}^{2}\lambda_{j}^{2}\ket{y_{i}}\bra{y_{j}}\Biggr)\Biggr)\\
    & =\beta_{E_{B}}\sum\limits_{i=1}^{r}\lambda_{i}^{4}\ket{y_{i}}\bra{y_{i}}.
    \end{split}
    \end{equation*}
    Hence $D^{\dagger}D=\frac{\beta_{E_{A}}}{\beta_{E_{B}}}S^{2}$. Therefore, we have
    \begin{equation}\label{Eq:Second_item}
    \begin{split}
    \|D\|_{\rm tr} & =\operatorname{tr}\sqrt{D^{\dagger}D}=\sqrt{\frac{\beta_{E_{A}}}{\beta_{E_{B}}}}\operatorname{tr}(S)=\sqrt{\frac{\beta_{E_{A}}}{\beta_{E_{B}}}}\sum\limits_{i=1}^{r}\lambda_{i}^{2}\braket{y_{i}|y_{i}}\\
    & =\sqrt{\beta_{E_{A}}}\sqrt{\beta_{E_{B}}}\left(\sum\limits_{i=1}^{r}\lambda_{i}^{2}-2\sum\limits_{i=1}^{r}\lambda_{i}^{4}+\sum\limits_{i=1}^{r}\lambda_{i}^{2}\sum\limits_{s=1}^{r}\lambda_{s}^{4}\right)\\
    & =\sqrt{\beta_{E_{A}}}\sqrt{\beta_{E_{B}}}\left(1-\sum\limits_{i=1}^{r}\lambda_{i}^{4}\right)=\sqrt{\beta_{E_{A}}[1-\operatorname{tr}(\rho_{A}^{2})]\beta_{E_{B}}[1-\operatorname{tr}(\rho_{B}^{2})]},
    \end{split}
    \end{equation}
    where $\rho_{A}=\operatorname{tr}_{B}(\ket{\psi}\bra{\psi})$ and $\rho_{B}=\operatorname{tr}_{A}(\ket{\psi}\bra{\psi})$.\par
    
    According to Eq.\eqref{Eq:two_item}, Eq.\eqref{Eq:First_item} and Eq.\eqref{Eq:Second_item}, we have
    \begin{equation*}
    \begin{split}
        \|\mathcal{Q}(\ket{\psi}\bra{\psi})\|_{\rm tr} & \leq\left\|\sum\limits_{i\neq j}\lambda_{i}\lambda_{j}\ket{u_{ij}}\bra{\bar{v}_{ij}}\right\|_{\rm tr}+\|D\|_{\rm tr}\\
        & =2\sqrt{\beta_{E_{A}}}\sqrt{\beta_{E_{B}}}\sum\limits_{i<j}\lambda_{i}\lambda_{j}+\sqrt{\beta_{E_{A}}[1-\operatorname{tr}(\rho_{A}^{2})]\beta_{E_{B}}[1-\operatorname{tr}(\rho_{B}^{2})]}.
    \end{split}
    \end{equation*}
    Combining this with $C(\ket{\psi})\geq 2\sqrt{\dfrac{2}{d(d-1)}}\sum\limits_{i<j}\lambda_{i}\lambda_{j}$ \cite{LowBound0}, we obtain
    \begin{equation}\label{Eq:LBnew_pure}
     C(\ket{\psi})\geq (\sqrt{\beta_{E_{A}}}\sqrt{\beta_{E_{B}}})^{-1}\sqrt{\frac{2}{d(d-1)}}\left(\|\mathcal{Q}(\ket{\psi}\bra{\psi})\|_{\rm tr}-\sqrt{\beta_{E_{A}}[1-\operatorname{tr}(\rho_{A}^{2})]\beta_{E_{B}}[1-\operatorname{tr}(\rho_{B}^{2})]}\right).
    \end{equation}
    This proves the theorem for the case where $\rho$ is a pure state.\par
    \noindent
    {\bf Case \Rmnum{2}}: Consider the case where $\rho$ is a mixed state. Let $\{p_i,\ket{\psi_i}\}$ be an optimal pure state decomposition of $\rho$ such that $C(\rho)=\sum\limits_{i}p_{i}C(\ket{\psi_i})$. Define
    \begin{flalign*}
        \ket{a}=\sum\limits_{k=1}^{m_{A}}\operatorname{tr}(\rho_{A}E_{k}^{A})\ket{h_k},\enspace & \ket{b}=\sum\limits_{l=1}^{m_{B}}\operatorname{tr}(\rho_{B}E_{l}^{B})\ket{w_l},\\
        (\rho_{i})_{A}=\operatorname{tr}_{B}(\ket{\psi_{i}}\bra{\psi_{i}}),\enspace & (\rho_{i})_{B}=\operatorname{tr}_{A}(\ket{\psi_{i}}\bra{\psi_{i}}),\\
        \ket{a_{i}}=\sum\limits_{k=1}^{m_{A}}\operatorname{tr}[(\rho_{i})_{A}E_{k}^{A}]\ket{h_k},\enspace & \ket{b_{i}}=\sum\limits_{l=1}^{m_{B}}\operatorname{tr}[(\rho_{i})_{B}E_{l}^{B}]\ket{w_l}.
    \end{flalign*}
    A direct calculation gives
    \begin{equation}\label{Eq:R_item}
    \begin{split}
        Q(\rho)=
        \sum\limits_{i}p_{i}Q(\ket{\psi_{i}}\bra{\psi_{i}})
        +\sum\limits_{i}p_{i}\ket{a_{i}}\bra{b_{i}}-\ket{a}\bra{b}=\sum\limits_{i}p_{i}Q(\ket{\psi_{i}}\bra{\psi_{i}})+R,
    \end{split}
    \end{equation}
    where $R:=\sum\limits_{i}p_{i}(\ket{a_{i}}-\ket{a})(\bra{b_{i}}-\bra{b})=\sum\limits_{i}p_{i}\ket{a_{i}}\bra{b_{i}}-\ket{a}\bra{b}$.\par
    
    By convexity of the trace norm and the Cauchy–Schwarz inequality, we obtain
    \begin{equation*}
    \begin{split}
        \|R\|_{\rm tr} & \leq\sum\limits_{i}p_{i}\|(\ket{a_{i}}-\ket{a})(\bra{b_{i}}-\bra{b})\|_{\rm tr}=\sum\limits_{i}p_{i}\|\ket{a_{i}}-\ket{a}\|\|\ket{b_{i}}-\ket{b}\|\\
        & =\sum\limits_{i}(\sqrt{p_{i}}\|\ket{a_{i}}-\ket{a}\|)(\sqrt{p_{i}}\|\ket{b_{i}}-\ket{b}\|)\\
        & \leq\sqrt{\sum\limits_{i}p_{i}\|\ket{a_{i}}-\ket{a}\|^{2}}\sqrt{\sum\limits_{i}p_{i}\|\ket{b_{i}}-\ket{b}\|^{2}}.
    \end{split}
    \end{equation*}
    Since $\sum\limits_{k=1}^{m_{A}}E_{k}^{A}\otimes E_{k}^{A}=\alpha_{E_{A}}I+\beta_{E_{A}}F$ and $\operatorname{tr}[(\rho_{i})_{A}-\rho_{A}]=0$, we have 
    \begin{equation*}
    \begin{split}
        \|\ket{a_{i}}-\ket{a}\|^{2} & =\sum\limits_{k=1}^{m_{A}}(\operatorname{tr}[((\rho_{i})_{A}-\rho_{A})E_{k}^{A}])^{2}\\
        & =\beta_{E_{A}}\operatorname{tr}[((\rho_{i})_{A}-\rho_{A})^{2}]=\beta_{E_{A}}(\operatorname{tr}((\rho_{i})_{A}^{2})-2\operatorname{tr}((\rho_{i})_{A}\rho_{A})+\operatorname{tr}(\rho_{A}^{2}))
    \end{split}
    \end{equation*}
    Hence $\sum\limits_{i}p_{i}\|\ket{a_{i}}-\ket{a}\|^{2}=\beta_{E_{A}}\left(\sum\limits_{i}p_{i}\operatorname{tr}((\rho_{i})_{A}^{2})-\operatorname{tr}(\rho_{A}^{2})\right)$. Similarly, since $\sum\limits_{l=1}^{m_{B}}E_{l}^{B}\otimes E_{l}^{B}=\alpha_{E_{B}}I+\beta_{E_{B}}F$ and $\operatorname{tr}[(\rho_{i})_{B}-\rho_{B}]=0$, we have $\sum\limits_{i}p_{i}\|\ket{b_{i}}-\ket{b}\|^{2}=\beta_{E_{B}}\left(\sum\limits_{i}p_{i}\operatorname{tr}((\rho_{i})_{B}^{2})-\operatorname{tr}(\rho_{B}^{2})\right)$. Therefore, we obtain
    \begin{equation}\label{Eq:R_inequality}
        \|R\|_{\rm tr}\leq\sqrt{\beta_{E_{A}}\Delta_{A}}\sqrt{\beta_{E_{B}}\Delta_{B}},
    \end{equation}
    where $\Delta_{A}=\sum\limits_{i}p_{i}\operatorname{tr}((\rho_{i})_{A}^{2})-\operatorname{tr}(\rho_{A}^{2})$ and $\Delta_{B}=\sum\limits_{i}p_{i}\operatorname{tr}((\rho_{i})_{B}^{2})-\operatorname{tr}(\rho_{B}^{2})$. Using Eq.\eqref{Eq:R_item}, convexity of the trace norm, and Eq.\eqref{Eq:R_inequality}, we obtain
    \begin{equation}\label{Eq:fluc_inequality}
    \begin{split}
        \sum\limits_{i}p_{i}\|\mathcal{Q}(\ket{\psi_{i}}\bra{\psi_{i}})\|_{\rm tr} & \geq\left\|\sum\limits_{i}p_{i}\mathcal{Q}(\ket{\psi_{i}}\bra{\psi_{i}})\right\|_{\rm tr}=\|\mathcal{Q}(\rho)-R\|_{\rm tr}\\
        & \geq\|\mathcal{Q}(\rho)\|_{\rm tr}-\|R\|_{\rm tr}\\
        & \geq\|\mathcal{Q}(\rho)\|_{\rm tr}-\sqrt{\beta_{E_{A}}\beta_{E_{B}}\Delta_{A}\Delta_{B}}
    \end{split}
    \end{equation}
    Write $c_{A}=\sum\limits_{i}p_{i}(1-\operatorname{tr}((\rho_{i})_{A}^{2}))$, $c_{B}=\sum\limits_{i}p_{i}(1-\operatorname{tr}((\rho_{i})_{B}^{2}))$. Since $\operatorname{tr}((\rho_{i})_{A}^{2})=\operatorname{tr}((\rho_{i})_{B}^{2})$, we have 
    \begin{equation}\label{Eq:conver_item}
        \sqrt{c_{A}c_{B}}=\sum\limits_{i}p_{i}\sqrt{[1-\operatorname{tr}((\rho_{i})_{A}^{2})][1-\operatorname{tr}((\rho_{i})_{B}^{2})]}.
    \end{equation}
    In addition, by AM-GM inequality, we have
    \begin{equation}\label{Eq:AMGM_inequality}
    \begin{split}
        (\sqrt{c_{A}c_{B}}+\sqrt{\Delta_{A}\Delta_{B}})^{2} & =c_{A}c_{B}+2\sqrt{c_{A}\Delta_{B}c_{B}\Delta_{A}}+\Delta_{A}\Delta_{B}\\
        & \leq c_{A}c_{B}+c_{A}\Delta_{B}+c_{B}\Delta_{A}+\Delta_{A}\Delta_{B}=(c_{A}+\Delta_{A})(c_{B}+\Delta_{B}).
    \end{split}
    \end{equation}
    Using Eq.\eqref{Eq:LBnew_pure}, Eq.\eqref{Eq:fluc_inequality}, Eq.\eqref{Eq:conver_item} and Eq.\eqref{Eq:AMGM_inequality}, we obtain
    \begin{equation*}
    \begin{split}
        C(\rho) & =\sum\limits_{i}p_{i}C(\ket{\psi_i})\\
        & \geq c_{0}\left(\sum\limits_{i}p_{i}\|\mathcal{Q}(\ket{\psi_{i}}\bra{\psi_{i}})\|_{\rm tr}-\sqrt{\beta_{E_{A}}\beta_{E_{B}}}\sum\limits_{i}p_{i}\sqrt{[1-\operatorname{tr}((\rho_{i})_{A}^{2})][1-\operatorname{tr}((\rho_{i})_{B}^{2})]}\right)\\
        & \geq c_{0}\left(\|\mathcal{Q}(\rho)\|_{\rm tr}-\sqrt{\beta_{E_{A}}\beta_{E_{B}}\Delta_{A}\Delta_{B}}-\sqrt{\beta_{E_{A}}\beta_{E_{B}}}\sqrt{c_{A}c_{B}}\right)\\
        & =c_{0}\left(\|\mathcal{Q}(\rho)\|_{\rm tr}-\sqrt{\beta_{E_{A}}\beta_{E_{B}}}\left(\sqrt{\Delta_{A}\Delta_{B}}+\sqrt{c_{A}c_{B}}\right)\right)\\
        & \geq c_{0}\left(\|\mathcal{Q}(\rho)\|_{\rm tr}-\sqrt{\beta_{E_{A}}\beta_{E_{B}}}\sqrt{(c_{A}+\Delta_{A})(c_{B}+\Delta_{B})}\right)\\
        & =c_{0}\left(\|\mathcal{Q}(\rho)\|_{\rm tr}-\sqrt{\beta_{E_{A}}[1-\operatorname{tr}(\rho_{A}^{2})]\beta_{E_{B}}[1-\operatorname{tr}(\rho_{B}^{2})]}\right),
    \end{split}
    \end{equation*}
    where $c_{0}=(\sqrt{\beta_{E_{A}}\beta_{E_{B}}})^{-1}\sqrt{\frac{2}{d(d-1)}}$. This completes the proof of the theorem. \qed

\section{The conical 2-designs used in Example \ref{ex:counter_upbound}}\label{Appendix example}

The following matrices constitute a conical 2-design $E_{A}=\{E_{k}^{A}\}_{k=1}^{7}$ on $\mathbb{C}^{2}$:
\begin{equation}
\begin{split}
    &
    E_{1}^{A}=\begin{pmatrix} 1 & 0\\ 0 & 0 \end{pmatrix},~ 
    E_{2}^{A}=\begin{pmatrix} 0 & 0\\ 0 & 1 \end{pmatrix},~ 
    E_{3}^{A}=\frac{1}{2}\begin{pmatrix} 1 & 1\\ 1 & 1 \end{pmatrix},~ 
    E_{4}^{A}=\frac{1}{2}\begin{pmatrix} 1 & -1\\ -1 & 1 \end{pmatrix},~\\
    &
    E_{5}^{A}=\frac{1}{2}\begin{pmatrix} 1 & -\mathrm{i}\\ \mathrm{i} & 1 \end{pmatrix},~ 
    E_{6}^{A}=\frac{1}{2}\begin{pmatrix} 1 & \mathrm{i}\\ -\mathrm{i} & 1 \end{pmatrix},~ 
    E_{7}^{A}=\sqrt{3}\begin{pmatrix} 1 & 0\\ 0 & 1 \end{pmatrix}. 
\end{split}
\end{equation}
In fact, since $\{E_{k}^{A}\}_{k=1}^{6}$ is a complete set of mutually unbiased bases, we have 
\begin{equation*}
    \sum\limits_{k=1}^{7}E_{k}^{A}\otimes E_{k}^{A}=4I+F,
\end{equation*}
where $I$ and $F$ denote the identity operator and the swap operator on $\mathbb{C}^{2}\otimes\mathbb{C}^{2}$.\par

Write $\omega:=e^{\frac{2\pi\mathrm{i}}{3}}$, then the following matrices constitute a conical 2-design $E_{B}=\{E_{l}^{B}\}_{l=1}^{12}$ on $\mathbb{C}^{3}$: 
\begin{equation}
\begin{split}
    &
    E_{1}^{B}=\begin{pmatrix} 1 & 0 & 0\\ 0 & 0 & 0\\ 0 & 0 & 0 \end{pmatrix},~
    E_{2}^{B}=\begin{pmatrix} 0 & 0 & 0\\ 0 & 1 & 0\\ 0 & 0 & 0 \end{pmatrix},~
    E_{3}^{B}=\begin{pmatrix} 0 & 0 & 0\\ 0 & 0 & 0\\ 0 & 0 & 1 \end{pmatrix},~\\
    &
    E_{4}^{B}=\frac{1}{3}\begin{pmatrix} 1 & 1 & 1\\ 1 & 1 & 1\\ 1 & 1 & 1 \end{pmatrix},~
    E_{5}^{B}=\frac{1}{3}\begin{pmatrix} 1 & \omega^{2} & \omega\\ \omega & 1 & \omega^{2}\\ \omega^{2} & \omega & 1 \end{pmatrix},~
    E_{6}^{B}=\frac{1}{3}\begin{pmatrix} 1 & \omega & \omega^{2}\\ \omega^{2} & 1 & \omega\\ \omega & \omega^{2} & 1 \end{pmatrix},~\\
    &
    E_{7}^{B}=\frac{1}{3}\begin{pmatrix} 1 & 1 & \omega^{2}\\ 1 & 1 & \omega^{2}\\ \omega & \omega & 1 \end{pmatrix},~
    E_{8}^{B}=\frac{1}{3}\begin{pmatrix} 1 & \omega^{2} & 1\\ \omega & 1 & \omega\\ 1 & \omega^{2} & 1 \end{pmatrix},~
    E_{9}^{B}=\frac{1}{3}\begin{pmatrix} 1 & \omega & \omega\\ \omega^{2} & 1 & 1\\ \omega^{2} & 1 & 1 \end{pmatrix},~\\
    &
    E_{10}^{B}=\frac{1}{3}\begin{pmatrix} 1 & 1 & \omega\\ 1 & 1 & \omega\\ \omega^{2} & \omega^{2} & 1 \end{pmatrix},~
    E_{11}^{B}=\frac{1}{3}\begin{pmatrix} 1 & \omega^{2} & \omega^{2}\\ \omega & 1 & 1\\ \omega & 1 & 1 \end{pmatrix},~
    E_{12}^{B}=\frac{1}{3}\begin{pmatrix} 1 & \omega & 1\\ \omega^{2} & 1 & \omega^{2}\\ 1 & \omega & 1 \end{pmatrix}.
\end{split}
\end{equation}
In fact, since $\{E_{l}^{B}\}_{l=1}^{12}$ is a complete set of mutually unbiased bases, we have 
\begin{equation*}
    \sum\limits_{l=1}^{12}E_{l}^{B}\otimes E_{l}^{B}=I+F,
\end{equation*}
where $I$ and $F$ denote the identity operator and the swap operator on $\mathbb{C}^{3}\otimes\mathbb{C}^{3}$.\par

\section{Comparability of linear lower bounds from different conical 2-designs}\label{Appendix:Comparability}
In this appendix, our goal is to prove the conjecture presented in Ref.\cite{HFWang}. This conjecture can be stated as follows. Taking $\mathcal{H}_{A}=\mathcal{H}_{B}=\mathcal{H}$ and $E_{A}=E_{B}=E=\{E_{k}\}_{k=1}^{m}$ in Proposition \ref{pp:lowbound_conical}, we obtain
\begin{equation}\label{def B_{E}}
    C(\rho)\geq B_{E}(\rho):=\beta_{E}^{-1}\sqrt{\frac{2}{d(d-1)}}\left(\|\mathcal{P}_{E}(\rho)\|_{\rm tr}-\beta_{E}-\alpha_{E}\right),
\end{equation}
where $\mathcal{P}_{E}(\rho)=\sum\limits_{k=1}^{m}\sum\limits_{l=1}^{m}\operatorname{tr}\bigl[\rho(E_{k}\otimes E_{l})\bigr]\ket{w_k}\bra{w_{l}}$. The conjecture presented in Ref.\cite{HFWang} asserts that the lower bounds given by Eq.\eqref{def B_{E}} form a totally ordered set with respect to the relation $\preceq$, defined by $B_{G}\preceq B_{E}$ if and only if $B_{G}(\rho)\leq B_{E}(\rho)$ for every bipartite state $\rho$ on $\mathcal{H}\otimes\mathcal{H}$. 

Firstly, we need the following lemma.

\begin{lemma}\label{inequality_lemma}
    Let $Q\in\mathcal{M}_{d}(\mathbb{C})$ be an orthogonal projection matrix (i.e. $Q=Q^{\dagger}=Q^{2}$). For each $r\in [1,+\infty)$, define the matrix $M_{r}:=\mathbb{I}_{d}+(r-1)Q$. Then, for any $Y\in\mathcal{M}_{d}(\mathbb{C})$, the following inequality holds:
    \begin{equation}
        \|M_{r}YM_{r}\|_{\rm tr}\geq\|Y\|_{\rm tr}+(r^{2}-1){\rm Re}\operatorname{tr}(QY).
    \end{equation}
\end{lemma}
\begin{proof}
     Define $R:=\mathbb{I}_{d}+(r^{-1}-1)Q=M_{r}^{-1}$ and $K:=\sqrt{1-r^{-2}}Q$. Then the three Hermitian matrices $M_{r},R,K$ commute pairwise. Clearly, the block matrix $T:=\begin{pmatrix}R & K\\ K & -R \end{pmatrix}$ is Hermitian. Since $[R,K]=0$ and $R^{2}+K^{2}=\mathbb{I}_{d}$, we have 
    \begin{equation*}
        T^{2}=\begin{pmatrix} R^{2}+K^{2} & RK-KR\\ KR-RK & K^{2}+R^{2} \end{pmatrix}=\mathbb{I}_{2d}.
    \end{equation*}
    Combining this with $T^{\dagger}=T$, we obtain that $T$ is a unitary matrix.\par
    Choose a unitary matrix $L$ such that ${\rm Re}\operatorname{tr}(LY)=\|Y\|_{\rm tr}$. Such a $L$ exists. Indeed, let $Y=U\Sigma V^{\dagger}$ be a singular value decomposition and take $L=VU^{\dagger}$. Then $L$ is a unitary matrix and $\operatorname{tr}(LY)=\operatorname{tr}(V\Sigma V^{\dagger})=\operatorname{tr}(\Sigma)=\|Y\|_{\rm tr}$.\par
    Since $T,L$ are unitary matrices, we obtain that $W:=T\begin{pmatrix} L & 0\\ 0 & \mathbb{I}_{d} \end{pmatrix}T^{\dagger}$ is a unitary matrix. Consequently, its upper-left block $D:=RLR+K^{2}$ satisfies $\|D\|_{\rm op}\leq 1$, where $\|X\|_{\rm op}:=\sup\limits_{\|\ket{\psi}\|=1}\|X\ket{\psi}\|$ denotes the operator norm.\par
    We claim that ${\rm Re}\operatorname{tr}(DZ)\leq\|Z\|_{\rm tr}$ for all $Z\in\mathcal{M}_{d}(\mathbb{C})$. Indeed, let $Z=U\Sigma V^{\dagger}$ be a singular value decomposition, and let $\sigma_{1},\cdots,\sigma_{n}$ denote all the non-zero singular values of $Z$. Then 
    \begin{equation*}
        \operatorname{Re}\operatorname{tr}(DZ)=\operatorname{Re}\operatorname{tr}(V^{\dagger}DU\Sigma)=\operatorname{Re}\Big(\sum\limits_{j=1}^{n}(V^{\dagger}DU)_{jj}\sigma_{j}\Big)=\sum\limits_{j=1}^{n}\sigma_{j}\operatorname{Re}[(V^{\dagger}DU)_{jj}].
    \end{equation*}
    Since $U,V$ are unitary matrices and $\|D\|_{\rm op}\leq 1$, we have
    \begin{equation*}
        \operatorname{Re}[(V^{\dagger}DU)_{jj}]\leq |(V^{\dagger}DU)_{jj}|\leq\|V^{\dagger}DU\|_{\rm op}\leq\|V^{\dagger}\|_{\rm op}\|D\|_{\rm op}\|U\|_{\rm op}\leq 1\cdot 1\cdot 1=1.
    \end{equation*}
    Hence
    \begin{equation*}
        \operatorname{Re}\operatorname{tr}(DZ)=\sum\limits_{j=1}^{n}\sigma_{j}\operatorname{Re}[(V^{\dagger}DU)_{jj}]\leq\sum\limits_{j=1}^{n}\sigma_{j}=\|Z\|_{\rm tr}.
    \end{equation*}
    Thus, the claim is proved.\par
    Now, we take $Z=M_{r}YM_{r}$. Using the above claim together with ${\rm Re}\operatorname{tr}(LY)=\|Y\|_{\rm tr}$ and $M_{r}K^{2}M_{r}=(r^{2}-1)Q$, we obtain 
    \begin{equation*}
        \begin{split}
            \|M_{r}YM_{r}\|_{\rm tr}& \geq {\rm Re}\operatorname{tr}(DM_{r}YM_{r})={\rm Re}\operatorname{tr}((RLR+K^{2})M_{r}YM_{r})\\
            & ={\rm Re}\operatorname{tr}(M_{r}^{-1}LM_{r}^{-1}M_{r}YM_{r})+{\rm Re}\operatorname{tr}(K^{2}M_{r}YM_{r})\\
            & ={\rm Re}\operatorname{tr}(LY)+{\rm Re}\operatorname{tr}(M_{r}K^{2}M_{r}Y)\\
            & =\|Y\|_{\rm tr}+(r^{2}-1){\rm Re}\operatorname{tr}(QY).
        \end{split}
    \end{equation*}
    This completes the proof of the lemma. 
\end{proof}

Now, we can prove the central result of this appendix. 
\begin{proposition}\label{comparethm}
    Let $E=\{E_{k}\}_{k=1}^{m}$ and $G=\{G_{l}\}_{l=1}^{n}$ be two conical 2-designs on the $d$-dimensional Hilbert space $\mathcal{H}$, with corresponding constants $\alpha_{E},\beta_{E}$ and $\alpha_{G},\beta_{G}$ as in Eq.\eqref{Eq:conical}. If $\frac{\alpha_{E}}{\beta_{E}}\geq\frac{\alpha_{G}}{\beta_{G}}$, then $B_{E}(\rho)\geq B_{G}(\rho)$ holds for any bipartite state $\rho$ on $\mathcal{H}\otimes\mathcal{H}$.    
\end{proposition}
\begin{proof}
    Let $F$ be the swap operator on $\mathcal{H}\otimes\mathcal{H}$, and let $\mathcal{R}(\rho):=\sum\limits_{i,j=1}^{d}\sum\limits_{s,t=1}^{d}\braket{is|\rho|jt}\ket{ij}\bra{st}$ denote the realigned matrix of $\rho$. Write $\ket{v_{k}}=\sum\limits_{i=1}^{d}\sum\limits_{j=1}^{d}\braket{i|E_{k}|j}\ket{ij}$, $\hat{\mathcal{E}}=\sum\limits_{k=1}^{m}\ket{w_{k}}\bra{v_{k}}$, and define
    \begin{equation}
        \mathcal{X}(\rho):=\mathcal{R}(\rho)F=\sum\limits_{p_{1},p_{2}=1}^{d}\sum\limits_{q_{1},q_{2}=1}^{d}\braket{p_{1}q_{2}|\rho|p_{2}q_{1}}\ket{p_{1}p_{2}}\bra{q_{1}q_{2}}.
    \end{equation}
    Then we have
    \begin{equation}\label{eq1_comparethm}
    \begin{split}
        \hat{\mathcal{E}}\mathcal{X}(\rho)\hat{\mathcal{E}}^{\dagger} & =\sum\limits_{k,l=1}^{m}\braket{v_{k}|\mathcal{X}(\rho)|v_{l}}\ket{w_{k}}\bra{w_{l}}\\
        & =\sum\limits_{k,l=1}^{m}\sum\limits_{i,j,s,t=1}^{d}\braket{j|E_{k}|i}\braket{s|E_{l}|t}\braket{ij|\mathcal{X}(\rho)|st}\ket{w_{k}}\bra{w_{l}}\\
        & =\sum\limits_{k,l=1}^{m}\sum\limits_{i,j,s,t=1}^{d}\braket{js|E_{k}\otimes E_{l}|it}\braket{it|\rho|js}\ket{w_{k}}\bra{w_{l}}\\
        & =\sum\limits_{k,l=1}^{m}\sum\limits_{j,s=1}^{d}\braket{js|(E_{k}\otimes E_{l})\rho|js}\ket{w_{k}}\bra{w_{l}}\\
        & =\sum\limits_{k,l=1}^{m}\operatorname{tr}\bigl[\rho(E_{k}\otimes E_{l})\bigr]\ket{w_k}\bra{w_{l}}=\mathcal{P}_{E}(\rho).
    \end{split}
    \end{equation}\par

    Let $\ket{\Phi_{d}}=\frac{1}{\sqrt{d}}\sum\limits_{i=1}^{d}\ket{ii}$ denote the maximally entangled state on $\mathcal{H}\otimes\mathcal{H}$, and define $Q:=\ket{\Phi_{d}}\bra{\Phi_{d}}=\frac{1}{d}\sum\limits_{i=1}^{d}\sum\limits_{j=1}^{d}\ket{ii}\bra{jj}$. A direct computation shows that $\operatorname{tr}\bigl[Q\mathcal{X}(\rho)\bigr]=\frac{1}{d}\operatorname{tr}(\rho)=\frac{1}{d}$ and 
    \begin{equation*}
    \begin{split}
        \hat{\mathcal{E}}^{\dagger}\hat{\mathcal{E}} & =\sum\limits_{k=1}^{m}\ket{v_{k}}\bra{v_{k}}=\sum\limits_{k=1}^{m}\sum\limits_{i,j=1}^{d}\sum\limits_{s,t=1}^{d}\braket{it|E_{k}\otimes E_{k}|js}\ket{ij}\bra{st}\\
        & =\sum\limits_{i,j=1}^{d}\sum\limits_{s,t=1}^{d}(\beta_{E}\delta_{is}\delta_{jt}+\alpha_{E}\delta_{ij}\delta_{st})\ket{ij}\bra{st}\\
        & =\beta_{E}\mathbb{I}_{d^{2}}+\alpha_{E}dQ.
    \end{split}
    \end{equation*}\par
We define $M_{t}=\mathbb{I}_{d^{2}}+(t-1)Q$ for all $t\in (0,+\infty)$. Write $t_{E}=\sqrt{1+\frac{d\alpha_{E}}{\beta_{E}}}$ and $U=\beta_{E}^{-1/2}\hat{\mathcal{E}}M_{1/t_{E}}$. Since $M_{s}M_{t}=M_{st}$ for all $s,t\in (0,+\infty)$, we have 
    \begin{equation}\label{eq2_comparethm}
    \begin{split}
        U^{\dagger}U 
        & =(\beta_{E}^{-1/2}\hat{\mathcal{E}}M_{1/t_{E}})^{\dagger}(\beta_{E}^{-1/2}\hat{\mathcal{E}}M_{1/t_{E}})=\beta_{E}^{-1}M_{1/t_{E}}^{\dagger}\hat{\mathcal{E}}^{\dagger}\hat{\mathcal{E}}M_{1/t_{E}}\\
        & =\beta_{E}^{-1}M_{1/t_{E}}(\beta_{E}\mathbb{I}_{d^{2}}+\alpha_{E}dQ)M_{1/t_{E}}\\
        & =M_{1/t_{E}}(\mathbb{I}_{d^{2}}+\frac{d\alpha_{E}}{\beta_{E}}Q)M_{1/t_{E}}\\
        & =M_{1/t_{E}}(\mathbb{I}_{d^{2}}+(t_{E}^{2}-1)Q)M_{1/t_{E}}\\
        & =M_{1/t_{E}}M_{t_{E}^{2}}M_{1/t_{E}}=\mathbb{I}_{d^{2}}.
    \end{split}
    \end{equation}
    Write $c_{d}:=\sqrt{\frac{2}{d(d-1)}}$. Using Eq.\eqref{eq1_comparethm}, $\hat{\mathcal{E}}=\sqrt{\beta_{E}}UM_{t_{E}}$, and Eq.\eqref{eq2_comparethm}, we obtain 
    \begin{equation}\label{eq3_comparethm}
    \begin{split}
        B_{E}(\rho) & =\beta_{E}^{-1}c_{d}(\|\mathcal{P}_{E}(\rho)\|_{\rm tr}-\alpha_{E}-\beta_{E})\\
        & =c_{d}(\|UM_{t_{E}}\mathcal{X}(\rho)M_{t_{E}}U^{\dagger}\|_{\rm tr}-\frac{\alpha_{E}}{\beta_{E}}-1)\\
        & =c_{d}(\|M_{t_{E}}\mathcal{X}(\rho)M_{t_{E}}\|_{\rm tr}-\frac{t_{E}^{2}+d-1}{d}).
    \end{split}
    \end{equation}
    Similarly, one can show that $B_{G}(\rho)=c_{d}(\|M_{t_{G}}\mathcal{X}(\rho)M_{t_{G}}\|_{\rm tr}-\frac{t_{G}^{2}+d-1}{d})$, where $t_{G}=\sqrt{1+\frac{d\alpha_{G}}{\beta_{G}}}$.\par
    Since $\frac{\alpha_{E}}{\beta_{E}}\geq\frac{\alpha_{G}}{\beta_{G}}>0$, we have $t_{E}\geq t_{G}>0$. Hence $r:=\frac{t_{E}}{t_{G}}\geq 1$. Now, we take $Y=M_{t_{G}}\mathcal{X}(\rho)M_{t_{G}}$. From Lemma \ref{inequality_lemma}, we have 
    \begin{equation*}
        \|M_{t_{E}}\mathcal{X}(\rho)M_{t_{E}}\|_{\rm tr}=\|M_{r}YM_{r}\|_{\rm tr} \geq \|M_{t_{G}}\mathcal{X}(\rho)M_{t_{G}}\|_{\rm tr}+(r^{2}-1){\rm Re}\operatorname{tr}\bigl[QM_{t_{G}}\mathcal{X}(\rho)M_{t_{G}}\bigr].
    \end{equation*}
    Combining this with $QM_{t_{G}}=M_{t_{G}}Q=t_{G}Q$ and $\operatorname{tr}\bigl[Q\mathcal{X}(\rho)\bigr]=\frac{1}{d}$, we obtain 
    \begin{equation*}
        \|M_{t_{E}}\mathcal{X}(\rho)M_{t_{E}}\|_{\rm tr}\geq \|M_{t_{G}}\mathcal{X}(\rho)M_{t_{G}}\|_{\rm tr}+(r^{2}-1)t_{G}^{2}{\rm Re}\operatorname{tr}\bigl[Q\mathcal{X}(\rho)\bigr]
        =\|M_{t_{G}}\mathcal{X}(\rho)M_{t_{G}}\|_{\rm tr}+\frac{t_{E}^{2}-t_{G}^{2}}{d}.
    \end{equation*}
    Hence
    \begin{equation*}
        \|M_{t_{E}}X(\rho)M_{t_{E}}\|_{\rm tr}-\frac{t_{E}^{2}+d-1}{d}\geq \|M_{t_{G}}X(\rho)M_{t_{G}}\|_{\rm tr}-\frac{t_{G}^{2}+d-1}{d}.
    \end{equation*}
    Therefore, $B_{E}(\rho)\geq B_{G}(\rho)$, which completes the proof.
\end{proof}

Indeed, replacing the condition $\alpha_{E}\geq\beta_{E}$ with $\alpha_{E}\geq 0$ does not affect the proof of Proposition \ref{comparethm}. Consequently, Theorem 1 in Ref.\cite{HFWang} is a direct corollary of Proposition \ref{comparethm}. 

\begin{remark}
    The Lean source code supporting Appendix \ref{Appendix:Comparability} is available at the following URL: 
    \begin{center}
    \small
    \url{https://github.com/the-omega-institute/trureturing/blob/2b610e9d06b868e6e118937c1251b072c4a2f154/D5/S3/Quantum/Entanglement/ConicalDesignConcurrenceComparability.lean}
    \end{center}
    This link points to the exact revision \texttt{2b610e9d06b8}. This revision specifies Lean~4.33.0 and mathlib~4.33.0; its \texttt{lake-manifest.json} pins the exact mathlib revision. From the repository root with those dependencies installed, the relevant build command is
    \begin{quote}
    \small
    \begin{verbatim}
    lake build D5.S3.Quantum.Entanglement.ConicalDesignConcurrenceComparability
    \end{verbatim}
    \end{quote}
    The formalization covers the comparability of linear lower bounds from different conical 2-designs, and the comparison between the lower bounds of concurrence from Proposition \ref{pp:lowbound_conical} and the bound given by Eq.(24) in Ref.\cite{LBLOO}. 
\end{remark}

\end{appendices}

\end{document}